\documentclass[
  aps,
  prd,
  twocolumn,
  amsmath,
  amssymb,
  nofootinbib,
  superscriptaddress,
  longbibliography,
  floatfix,
]{revtex4-2}

\usepackage{bm}
\usepackage{graphicx}
\usepackage{xcolor}
\newcommand{\newtext}[1]{#1}   
\usepackage{hyperref}
\hypersetup{hidelinks}

\newif\ifcodelinks
\codelinksfalse
\usepackage{fontawesome5}
\definecolor{codelinkcolor}{RGB}{0,70,150}
\newcommand{\coderepo}{https://github.com/contaldi/GAIA-Analysis}
\makeatletter
\begingroup\catcode`\#=12 \gdef\codelink@hash{#}\endgroup
\newcommand{\codelink}[4]{%
  \ifx\relax#3\relax
    \expandafter\xdef\csname codeurl@#1\endcsname{\coderepo/#2}%
  \else
    \expandafter\xdef\csname codeurl@#1\endcsname
      {\coderepo/#2\codelink@hash L#3-L#4}%
  \fi}
\newcommand{\codelink@icon}[1]{%
  \href{\csname codeurl@#1\endcsname}%
       {\textcolor{codelinkcolor}{\normalfont\small\faGithub}}}
\DeclareRobustCommand{\gh}[1]{\ifcodelinks
  \@ifundefined{codeurl@#1}%
    {\textbf{??}\@latex@warning{Code link `#1' undefined}}%
    {\,\codelink@icon{#1}}\fi}
\ifcodelinks
\let\codelink@tagform\tagform@
\def\tagform@#1{%
  \ifx\df@label\@empty \codelink@tagform{#1}%
  \else\@ifundefined{codeurl@\df@label}{\codelink@tagform{#1}}%
    {\@ifundefined{codeside@\df@label}
      {\hbox{\llap{\codelink@icon{\df@label}\hskip0.3em}\codelink@tagform{#1}}}%
      {\hbox{\codelink@tagform{#1}\rlap{\hskip0.3em\codelink@icon{\df@label}}}}}%
  \fi}
\fi
\newcommand{\codelinkright}[1]{%
  \@for\codelink@l:=#1\do{\expandafter\gdef\csname codeside@\codelink@l\endcsname{}}}
\codelinkright{eq:tangency,eq:l1_general,eq:aE_aB_wave,eq:time_parity,eq:mu2_hc}
\makeatother
\codelink{repo}{tree/DR4_pre_release}{}{}
\codelink{tests}{tree/DR4_pre_release/tests}{}{}
\codelink{numbers}{blob/DR4_pre_release/paper_numbers.sh}{}{}
\codelink{quaia-makemap}{blob/DR4_pre_release/QUAIA_MakeMap.py}{}{}
\codelink{gaia-makemap}{blob/DR4_pre_release/GAIA_MakeMap.py}{}{}
\codelink{analyse}{blob/DR4_pre_release/Analyse.py}{}{}
\codelink{master-bound}{blob/DR4_pre_release/MASTER_bound.py}{}{}
\codelink{master}{blob/DR4_pre_release/MASTER.py}{}{}
\codelink{correlations}{blob/DR4_pre_release/Correlation_functions.py}{203}{498}
\codelink{corr-fit}{blob/DR4_pre_release/make_figures.py}{126}{151}
\codelink{figures}{blob/DR4_pre_release/make_figures.py}{}{}
\codelink{null-tests}{blob/DR4_pre_release/null_tests.py}{}{}
\codelink{gaia-flags}{blob/DR4_pre_release/fetch_gaia_flags.py}{}{}
\codelink{parity-tests}{blob/DR4_pre_release/systematics_tolerance.py}{}{}
\codelink{projection-cost}{blob/DR4_pre_release/projection_cost.py}{}{}
\codelink{robustness}{blob/DR4_pre_release/robustness.py}{}{}
\codelink{snr-cut}{blob/DR4_pre_release/snr_cut_test.py}{}{}
\codelink{epoch-sampling}{blob/DR4_pre_release/epoch_sampling_test.py}{}{}
\codelink{sampling-response}{blob/DR4_pre_release/sampling_response.py}{}{}
\codelink{darling-comparison}{blob/DR4_pre_release/darling_comparison.py}{}{}
\codelink{crf3-fetch}{blob/DR4_pre_release/fetch_crf3.py}{}{}
\codelink{crf3-cross}{blob/DR4_pre_release/crf3_cross.py}{}{}
\codelink{pixel-size}{blob/DR4_pre_release/pixel_size_test.py}{}{}
\codelink{simulator}{blob/DR4_pre_release/simulator.py}{}{}
\codelink{forecast}{blob/DR4_pre_release/simulator.py}{993}{1005}
\codelink{dr4-prerelease}{blob/DR4_pre_release/DR4_prerelease.py}{}{}
\codelink{snr-hist}{blob/DR4_pre_release/QUAIA_MakeMap.py}{129}{139}
\codelink{multipole-fractions}{blob/DR4_pre_release/tests/test_response.py}{66}{73}
\codelink{limits-table}{blob/DR4_pre_release/MASTER_bound.py}{384}{400}
\codelink{fig-maps}{blob/DR4_pre_release/make_figures.py}{77}{123}
\codelink{fig-spectra}{blob/DR4_pre_release/make_figures.py}{38}{74}
\codelink{fig-corr}{blob/DR4_pre_release/make_figures.py}{154}{177}
\codelink{pixelcov}{blob/DR4_pre_release/pixelcov.py}{}{}
\codelink{pm-corr-fetch}{blob/DR4_pre_release/fetch_gaia_flags.py}{}{}
\codelink{freq-bounds}{blob/DR4_pre_release/frequency_bounds.py}{}{}
\codelink{fig-frequency}{blob/DR4_pre_release/frequency_bounds.py}{141}{188}
\codelink{tab-tilt}{blob/DR4_pre_release/frequency_bounds.py}{208}{213}
\codelink{eq:deflection}{blob/DR4_pre_release/tests/_physics.py}{58}{71}
\codelink{eq:parity_transform}{blob/DR4_pre_release/tests/test_projection.py}{90}{99}
\codelink{eq:quadrature}{blob/DR4_pre_release/MASTER_bound.py}{158}{158}
\codelink{eq:cl_estimator}{blob/DR4_pre_release/MASTER_bound.py}{161}{164}
\codelink{eq:cl_response}{blob/DR4_pre_release/MASTER_bound.py}{197}{203}
\codelink{eq:Rcoeff}{blob/DR4_pre_release/tests/test_response.py}{97}{112}
\codelink{eq:v2_def}{blob/DR4_pre_release/MASTER_bound.py}{359}{363}
\codelink{eq:omega_hc}{blob/DR4_pre_release/MASTER_bound.py}{172}{174}
\codelink{eq:omega_total}{blob/DR4_pre_release/MASTER_bound.py}{374}{380}
\codelink{eq:omega_from_P2}{blob/DR4_pre_release/MASTER_bound.py}{167}{169}
\codelink{eq:inherited}{blob/DR4_pre_release/QUAIA_MakeMap.py}{80}{86}
\codelink{eq:transfer}{blob/DR4_pre_release/epoch_sampling_test.py}{122}{123}
\codelink{eq:fc}{blob/DR4_pre_release/MASTER_bound.py}{358}{358}
\codelink{eq:pixel_mean}{blob/DR4_pre_release/pixelcov.py}{77}{104}
\codelink{eq:source_cov}{blob/DR4_pre_release/pixelcov.py}{43}{48}
\codelink{eq:noise_draw}{blob/DR4_pre_release/pixelcov.py}{157}{170}
\codelink{eq:components}{blob/DR4_pre_release/MASTER_bound.py}{154}{155}
\codelink{eq:glide}{blob/DR4_pre_release/tests/_physics.py}{32}{37}
\codelink{eq:rot}{blob/DR4_pre_release/tests/_physics.py}{40}{44}
\codelink{eq:derived_filters}{blob/DR4_pre_release/Analyse.py}{275}{323}
\codelink{eq:master}{blob/DR4_pre_release/MASTER.py}{42}{70}
\codelink{eq:coupling_int}{blob/DR4_pre_release/MASTER.py}{42}{71}
\codelink{eq:wigner_jacobi}{blob/DR4_pre_release/MASTER.py}{20}{39}
\codelink{eq:sigma_ep}{blob/DR4_pre_release/simulator.py}{874}{897}
\codelink{eq:floor_dr3}{blob/DR4_pre_release/MASTER_bound.py}{177}{192}
\codelink{eq:forecast_dr4}{blob/DR4_pre_release/simulator.py}{993}{1005}
\codelink{eq:c2_measured}{blob/DR4_pre_release/MASTER_bound.py}{350}{354}
\codelink{eq:our_bound}{blob/DR4_pre_release/MASTER_bound.py}{384}{392}
\codelink{eq:splitmap}{blob/DR4_pre_release/null_tests.py}{118}{122}
\codelink{eq:parity_chi2}{blob/DR4_pre_release/systematics_tolerance.py}{209}{212}
\codelink{eq:antipodal_D}{blob/DR4_pre_release/systematics_tolerance.py}{99}{107}
\codelink{eq:omega_eff}{blob/DR4_pre_release/frequency_bounds.py}{62}{88}
\codelink{eq:omega_narrow}{blob/DR4_pre_release/frequency_bounds.py}{91}{95}
\codelink{eq:omega_tilt}{blob/DR4_pre_release/frequency_bounds.py}{62}{88}
\codelink{eq:omega_PI}{blob/DR4_pre_release/frequency_bounds.py}{98}{107}
\codelink{eq:h0_equiv}{blob/DR4_pre_release/frequency_bounds.py}{110}{112}
\codelink{eq:tangent_basis}{blob/DR4_pre_release/tests/_physics.py}{11}{24}
\codelink{eq:vcomponents}{blob/DR4_pre_release/tests/_physics.py}{27}{29}
\codelink{eq:cosmic_variance}{blob/DR4_pre_release/MASTER_bound.py}{177}{192}
\codelink{eq:pseudo_cl}{blob/DR4_pre_release/MASTER.py}{42}{70}
\codelink{eq:quadrature_app}{blob/DR4_pre_release/MASTER_bound.py}{158}{158}
\codelink{eq:tangency}{blob/DR4_pre_release/tests/test_response.py}{32}{38}
\codelink{eq:l1_general}{blob/DR4_pre_release/MASTER_bound.py}{55}{78}
\codelink{eq:TT}{blob/DR4_pre_release/tests/_physics.py}{47}{55}
\codelink{eq:single_wave_spin1}{blob/DR4_pre_release/tests/test_response.py}{125}{143}
\codelink{eq:aE_aB_wave}{blob/DR4_pre_release/tests/test_response.py}{125}{143}
\codelink{eq:Nl}{blob/DR4_pre_release/Correlation_functions.py}{162}{171}
\codelink{eq:aE_response}{blob/DR4_pre_release/Correlation_functions.py}{174}{183}
\codelink{eq:mu2_hc}{blob/DR4_pre_release/tests/test_normalisation.py}{38}{44}
\codelink{eq:fivepar}{blob/DR4_pre_release/DR4_prerelease.py}{127}{130}
\codelink{eq:Stt}{blob/DR4_pre_release/epoch_sampling_test.py}{63}{65}
\codelink{eq:slope}{blob/DR4_pre_release/epoch_sampling_test.py}{63}{65}
\codelink{eq:even_cancels}{blob/DR4_pre_release/tests/test_transfer.py}{54}{58}
\codelink{eq:hc_main}{blob/DR4_pre_release/simulator.py}{649}{650}
\codelink{eq:band_integral}{blob/DR4_pre_release/frequency_bounds.py}{62}{88}
\codelink{eq:spin1}{blob/DR4_pre_release/MASTER_bound.py}{148}{158}
\codelink{eq:aEaB_projection}{blob/DR4_pre_release/MASTER_bound.py}{148}{158}
\codelink{eq:presidual}{blob/DR4_pre_release/DR4_prerelease.py}{127}{130}
\codelink{eq:sigma_mu}{blob/DR4_pre_release/tests/test_simulator.py}{18}{26}
\codelink{eq:time_parity}{blob/DR4_pre_release/epoch_sampling_test.py}{89}{106}
\codelink{eq:only_odd}{blob/DR4_pre_release/tests/test_transfer.py}{54}{58}
\codelink{eq:almxfl}{blob/DR4_pre_release/Analyse.py}{275}{279}
\codelink{eq:kappa_lm}{blob/DR4_pre_release/Analyse.py}{318}{323}
\codelink{eq:gamma_lm}{blob/DR4_pre_release/Analyse.py}{275}{279}

\newcommand{\nhat}{\hat{n}}
\newcommand{\phat}{\hat{p}}

\newcommand{\ethat}{\hat{e}_\theta}
\newcommand{\ephat}{\hat{e}_\phi}

\newcommand{\zhat}{\hat{z}}
\newcommand{\dnv}{\delta\hat{n}}

\newcommand{\aE}{a^{E}_{\ell m}}
\newcommand{\aB}{a^{B}_{\ell m}}
\newcommand{\Cl}[1]{C_\ell^{#1}}
\newcommand{\muas}{\mu\mathrm{as}}
\newcommand{\muasyr}{\mu\mathrm{as}\,\mathrm{yr}^{-1}}
\newcommand{\masyr}{\mathrm{mas}\,\mathrm{yr}^{-1}}
\newcommand{\code}[1]{\texttt{#1}}
\newcommand{\OmegaBound}{1.8\times10^{-1}}        
\newcommand{\hcBound}{3.3\times10^{-11}}          
\newcommand{\OmegaMeas}{6.8\times10^{-2}}         
\newcommand{\hcMeas}{2.0\times10^{-11}}           
\newcommand{\vTwoBound}{3.5}                      
\newcommand{\OmegaFloor}{2.4\times10^{-3}}        
\newcommand{\hcFloor}{3.8\times10^{-12}}          
\newcommand{\OmegaFour}{2.4\times10^{-4}}         
\newcommand{\hcFour}{2.4\times10^{-12}}           

\begin{document}

\title{A bound on the nanohertz gravitational-wave background from\texorpdfstring{\\}{ }
       \textit{Gaia}~DR3 quasar proper motions, and a forecast for DR4}

\author{Carlo~R.~Contaldi}
\affiliation{Department of Physics, Imperial College London, SW7 2AZ, London, United Kingdom}
\email{c.contaldi@imperial.ac.uk}

\author{Giorgio Mentasti}
\affiliation{Universit\'e Paris Cit\'e, CNRS, Astroparticule et Cosmologie, F-75013 Paris, France}
\email{giorgio@apc.in2p3.fr}

\date{\today}

\begin{abstract}
Astrometric surveys are sensitive to a stochastic gravitational-wave (GW) background at
nanohertz frequencies, with systematics that are independent of those of pulsar timing
arrays. We use the proper motions of the $1.3\times10^{6}$ quasars of the Quaia
catalogue, built from \textit{Gaia}~DR3, to bound the energy density of the background.
We decompose the proper-motion field into $E$ and $B$ modes with a spin-1 harmonic
transform, and we use the fact that the response to a background has no power below the
quadrupole and equal $E$- and $B$-mode power at every multipole. Including the sampling
variance of the quadrupole, we obtain $\Omega_{\rm GW} < \OmegaBound$ and
$h_c < \hcBound$ at $95\%$ confidence for $f_c = 1/T = 11.35$~nHz, while limits on the
realised quadrupole power, constructed as in previous analyses, give $0.088$ and $0.046$.
The bound is not limited by noise, since the measured quadrupole lies a factor of $28$
above the statistical floor. We show that this excess violates the equality of $E$ and
$B$ power at $3.0\sigma$ and has the parity of a pattern that is odd under the antipodal
map, as expected for errors coherent along the scan circles. The same pattern is found,
with the same amplitude, in the \textit{Gaia}-CRF3 quasars that are not in Quaia, which
places it in the astrometric solution rather than in the source population. Using a
simulator of the \textit{Gaia} epoch astrometry calibrated on the DR4 pre-release, we
forecast a statistical sensitivity of $\sigma(\Omega_{\rm GW}) = \OmegaFour$ at
$5.85$~nHz for \textit{Gaia}~DR4, which can only be reached if the correlated systematic
is substantially reduced. The analysis pipeline is publicly available.
\end{abstract}

\maketitle

\section{Introduction}
\label{sec:intro}

Pulsar timing arrays (PTAs) have reported evidence for a common low-frequency signal in
the data of NANOGrav~\cite{NANOGrav:2023gor}, EPTA/InPTA~\cite{EPTA:2023fyk},
PPTA~\cite{PPTA:2023gor} and CPTA~\cite{CPTA:2023hrp}. The signal shows the
Hellings--Downs (HD) angular correlation~\cite{Hellings:1983fr} expected from a
stochastic background of gravitational waves (GWs). Such a background is described by
its characteristic strain $h_c(f)$ at frequency $f$ or, equivalently, by its energy
density per logarithmic frequency interval in units of the critical density,
$\Omega_{\rm GW}(f) = 2\pi^2 f^2 h_c^2(f)/3H_0^2$, where $H_0$ is the Hubble constant.
A population of inspiralling supermassive black hole binaries gives
$h_c(f) = A\,(f/f_{\rm yr})^{-2/3}$, with $f_{\rm yr} = 1\,\mathrm{yr}^{-1}$, which is
compatible with the PTA data for $A \simeq 2.4\times10^{-15}$. However, sources in the
early Universe, which predict different spectra, remain viable, and independent
measurements in the same band are needed to distinguish between them.

A GW crossing the line of sight to a distant source deflects its apparent direction, so
that a background produces a correlated pattern of apparent proper motions across the
sky~\cite{Pyne:1995iy,Gwinn:1996gh,Book:2010pf}. The pattern is dominated by the
quadrupole, and a survey with a baseline $T$ is sensitive to frequencies
$f\lesssim1/T$, which for a mission lasting a few years falls in the PTA band. The
correlation functions of this signal have been computed for general polarisations and
observables in~\cite{Mihaylov:2018uqm,OBeirne:2018slh,Caliskan:2023cqm,Inomata:2024kfm,allen2024pulsar},
extended to observers within the solar system in~\cite{Mentasti:2023solar}, and to
sources at finite distances, from the solar system to the Galaxy, in~\cite{Perna:2025bdu}. In
previous work~\cite{Mentasti:2024fgt,Mentasti:2025unified}, we gave a unified
description of astrometry, pulsar timing and time-resolved cosmic shear in terms of
spin-weighted harmonics, which is the framework we use here.

Astrometry therefore probes the PTA band with systematics that are independent of those
of timing arrays, since it shares neither the instrument, the reference frame nor the
sources of noise. In addition, it constrains backgrounds of any origin without
assumptions on the source population and, with time-resolved data, its band extends up
to the Nyquist frequency of the sampling, which is of order $10^{2}$~nHz for
\textit{Gaia}. This complementarity has motivated studies of the cross-correlation
between astrometry and pulsar timing~\cite{Vaglio:2025gaia,Fink:2025cross,Perna:2026zww} and of
likelihoods based on machine learning~\cite{Caldarola:2024nn}.

The \textit{Gaia} mission~\cite{GaiaMission:2016} scanned the whole sky between 2014 and
2025, measuring the positions, parallaxes and proper motions of more than $10^9$
sources. Its third data release (DR3)~\cite{GaiaDR3:2022} provides astrometric solutions
over a baseline of $T = 34$ months for more than $10^6$
quasars~\cite{GaiaCRF3:2022,StoreyFisher:2023cwr}, whose intrinsic transverse motions
are far too small to be measured. This means that any coherent pattern in the quasar
proper motions is either a frame effect, a systematic of the astrometric solution, or a
physical signal such as a GW background. The fourth data release (DR4), based on $66$
months of data, will publish for the first time the epoch astrometry of each
source~\cite{GaiaDR4pre:2026}. In this case, the fit that turns the individual
measurements into proper motions becomes part of the analysis.

Several analyses have used astrometric data to bound a stochastic background. The first
constraints came from the quasar proper motions measured by very-long-baseline
interferometry (VLBI)~\cite{Gwinn:1996gh,Darling:2018hmc} and by
\textit{Gaia}~\cite{Klioner:2014mba,GaiaCRF3:2022}. The fit of a dipole and a quadrupole
to the \textit{Gaia}~DR3 quasar proper motions in~\cite{Jaraba:2023djs} gave
$h_{70}^2\,\Omega_{\rm GW} \lesssim 0.087$, with
$h_{70} \equiv H_0/(70\,\mathrm{km\,s^{-1}\,Mpc^{-1}})$, and $\lesssim 0.024$ from VLBI.
More recently, the analysis of the Quaia catalogue in~\cite{Darling:2025hdc} obtained
$h_{70}^2\,\Omega_{\rm GW} \le 0.023$ from the quadrupole power of the curl component
and $\le 0.0096$ from an astrometric HD correlation, both at $95\%$ confidence. In turn, the
simulations in~\cite{Akhmetov:2026gaia} found a minimum detectable strain of $10^{-11}$
for DR3 and $\sim 3\times10^{-12}$ for DR4.

Astrometry is also sensitive to individual sources of GWs. The deflection pattern of a
single binary is known~\cite{Klioner:2014mba,Moore:2017ity}, and the joint likelihood
of the \textit{Gaia}-CRF3 quasar proper motions and of the orbital decay of eleven
binary pulsars in~\cite{Filipello:2026joint} gave $h_0 \le 6.4\times10^{-11}$ at
$0.4$~nHz for a single continuous wave. We compare our results with all of these
constraints, taking $H_0 = 70\,\mathrm{km\,s^{-1}\,Mpc^{-1}}$, i.e.\ $h_{70} = 1$,
throughout.

In this work, we derive a bound on the nanohertz GW background from the proper motions
of the Quaia quasars and forecast the sensitivity of \textit{Gaia}~DR4. We decompose
the proper-motion field into $E$ and $B$ modes and use two exact properties of the
response, namely that it has no power below the quadrupole and that it carries equal
$E$- and $B$-mode power at every multipole. The first allows us to remove the dominant
frame effects without any loss of signal, while the second provides a test of whether
the measured power can be due to a background. Unlike previous analyses, our bound
includes the sampling variance of the quadrupole, which is large since the quadrupole
has only a few modes on the observed sky. We find that the measured quadrupole lies
well above the statistical floor and violates the equality of $E$ and $B$ power, which
shows that the bound is set by a correlated systematic of the astrometric solution
rather than by noise. We then forecast the sensitivity of DR4 with a simulator of the
epoch astrometry calibrated on the DR4 pre-release. The analysis pipeline is publicly
available,\footnote{\url{https://github.com/contaldi/GAIA-Analysis}} and a single
script in it regenerates every number quoted in this paper.

This paper is organised as follows. In section~\ref{sec:response}, we summarise the
astrometric response to a GW background and its decomposition into $E$ and $B$ modes.
In section~\ref{sec:pipeline}, we describe the data and the construction of the angular
power spectra, and in section~\ref{sec:systematic} we present the measured spectra and
show that they are dominated by a correlated systematic. We derive the bound on the
background and compare it with previous constraints in section~\ref{sec:limits}, and we
forecast the sensitivity of DR4 in section~\ref{sec:dr4}. We summarise our results in
section~\ref{sec:summary}. The appendices give the proof of the equality of the $E$- and
$B$-mode power, the normalisation of the response, the effect of the astrometric fit on
the signal, the coupling matrices of the MASTER estimator, the robustness
tests, and an amendment to~\cite{Mentasti:2025unified}.

\section{The astrometric response to a GW background}
\label{sec:response}

In this section, we summarise the effect of a GW background on the apparent positions of
distant sources and the decomposition of the resulting proper-motion field into $E$ and
$B$ modes. We then state the two properties of the response on which the analysis
relies, and we relate the quadrupole of the measured proper motions to the energy
density of the background.

\subsection{The deflection and the proper motion}
\label{sec:deflection}

A GW with transverse-traceless metric perturbation $h_{ij}$, propagating along the
direction $\phat$, deflects the apparent direction $\nhat$ of a distant source
by~\cite{Pyne:1995iy,Gwinn:1996gh,Book:2010pf}
\begin{equation}
\delta n^i = \frac{n^i + p^i}{2\left(1 + \phat\cdot\nhat\right)}\,
             h_{jk}\, n^j n^k \;-\; \frac{1}{2}\, h^{i}_{\ \,j}\, n^j .
\label{eq:deflection}
\end{equation}
This expression neglects the terms evaluated at the source, which are the analogue of
the pulsar term in timing and are suppressed by a factor $c/2\pi f D_{\rm src}$ for a
source at distance $D_{\rm src}$~\cite[Sec.~II\,G]{Book:2010pf}. For a quasar at a
distance of order a gigaparsec this factor is $\sim10^{-10}$ at $f = 10$~nHz, so that
Eq.~\eqref{eq:deflection} holds for every quasar down to frequencies of order
$10^{-17}$~Hz, where the GW wavelength becomes comparable with the distance to the
sources. Since $\delta n^i n_i = 0$ for any $h_{ij}$ and $\phat$, the deflection is a
vector field tangent to the sphere, and the observable is its time derivative, the
proper motion
\begin{equation}
\bm{\mu}(\nhat,t) \equiv \partial_t\,\dnv(\nhat,t) .
\label{eq:mu_def}
\end{equation}
For a wave of frequency $f$, the proper motion has an amplitude $2\pi f\,|\dnv|$. In
section~\ref{sec:pipeline}, we identify it with the catalogue proper motion averaged
over the sources in each pixel, while the effect of the finite baseline over which it
is measured is described in section~\ref{sec:normalisation}.

\subsection{\texorpdfstring{$E$}{E} and \texorpdfstring{$B$}{B} modes}
\label{sec:ebmodes}

We describe the proper motion at a given time, $\bm{\mu}(\nhat)$, by its components
$(\mu_\theta,\mu_\phi)$ in the right-handed basis $(\ethat,\ephat)$ of the spherical
coordinates $(\theta,\phi)$, which point south and east. By the Helmholtz--Hodge
theorem, any tangent field on the sphere can be written in terms of two scalar
potentials as
\begin{equation}
\bm{\mu}(\nhat) = \nabla W(\nhat) \;+\; \nhat \times \nabla \Psi(\nhat) .
\label{eq:helmholtz}
\end{equation}
The gradient of $W$ gives the $E$, or divergence, component of the field, and the curl
of $\Psi$ gives the $B$, or rotational, component, in analogy with the polarisation of the
Cosmic Microwave Background (CMB)~\cite{Zaldarriaga:1996xe,Kamionkowski:1996ks}.
Expanding the potentials in the spherical harmonics $Y_{\ell m}$, the field becomes a
sum over vector spherical harmonics~\cite{Mignard:2012ni,Hu:1997hp},
\begin{equation}
\bm{\mu}(\nhat) = \sum_{\ell \geq 1}\sum_{m=-\ell}^{\ell}
   \left[\, \aE\, \bm{Y}^E_{\ell m}(\nhat)
          + \aB\, \bm{Y}^B_{\ell m}(\nhat) \,\right] ,
\label{eq:vsh_expansion}
\end{equation}
where $\bm{Y}^{E}_{\ell m} = \nabla Y_{\ell m}/\sqrt{\ell(\ell+1)}$ and
$\bm{Y}^{B}_{\ell m} = \nhat\times\nabla Y_{\ell m}/\sqrt{\ell(\ell+1)}$ are orthonormal
on the full sphere. The sum starts at $\ell = 1$, since both the gradient and the curl
of the monopole vanish.

The two components have opposite parity. Under the inversion $\nhat\to-\nhat$, the
coefficients transform as
\begin{equation}
\aE \xrightarrow{\;P\;} (-1)^{\ell}\,\aE ,
\qquad
\aB \xrightarrow{\;P\;} (-1)^{\ell+1}\,\aB ,
\label{eq:parity_transform}
\end{equation}
so that $E$ behaves as a scalar and $B$ as a pseudoscalar. This means that the $EB$
cross-correlation vanishes for any statistically parity-invariant field, which makes it
a null test. It also means that a field that changes sign under the antipodal map,
$\bm{\mu}(-\nhat) = -\bm{\mu}(\nhat)$, contains only $E$ modes at even and $B$ modes at
odd multipoles, while a field with $\bm{\mu}(-\nhat) = \bm{\mu}(\nhat)$ contains only
the complementary set. We show in section~\ref{sec:systematic} that this distinction is
central to the interpretation of the data.

In practice, we compute the coefficients with a single spin-1 harmonic transform. The
combinations ${}_{\pm1}\mu \equiv \mu_\theta \pm i \mu_\phi$ have spin weight $\pm1$
and are expanded in the spin-weighted spherical harmonics
${}_{\pm1}Y_{\ell m}$~\cite{Newman:1966ub,Goldberg:1966uu} as
\begin{equation}
{}_{\pm 1}\mu(\nhat) = -\sum_{\ell m} \left(\aE \pm i\,\aB\right)\,
   {}_{\pm 1}Y_{\ell m}(\nhat) ,
\label{eq:spin1}
\end{equation}
which, on the $N_{\rm pix}$ equal-area pixels of the Hierarchical Equal Area
isoLatitude Pixelation (HEALPix)~\cite{Gorski:2004by,Zonca:2019vzt}, is inverted by
the quadrature
\begin{equation}
\aE \pm i\,\aB
 \simeq -\frac{4\pi}{N_{\rm pix}}\sum_p \left({}_{\pm1}\mu\right)_p
    \left[{}_{\pm1}Y_{\ell m}\right]^{*}_p ,
\label{eq:quadrature}
\end{equation}
where the sum runs over the sky pixels $p$. This is the convention of the treatment of CMB polarisation in terms of the Stokes
parameters $Q\pm iU$, and we have verified its sign numerically on pure gradient and
pure curl fields. Since the components and the spin-weighted harmonics transform in
the same way under a rotation of the local basis, the result does not depend on the
orientation of the basis from pixel to pixel.

For a statistically isotropic field, the coefficients satisfy
$\langle a^{X}_{\ell m}a^{Y*}_{\ell'm'}\rangle = C_\ell^{XY}\delta_{\ell\ell'}\delta_{mm'}$,
with $X,Y \in \{E,B\}$, and we estimate the spectra from the $2\ell+1$ modes at each
multipole as
\begin{equation}
\widehat{C}^{X}_\ell
 = \frac{1}{2\ell+1}\sum_{m=-\ell}^{\ell} \left|a^{X}_{\ell m}\right|^2 .
\label{eq:cl_estimator}
\end{equation}
For a Gaussian field, this estimator has a fractional variance of $2/(2\ell+1)$, i.e.\
$63\%$ on the quadrupole, which limits the precision of any measurement dominated by
$\ell = 2$. On a cut sky, Eq.~\eqref{eq:cl_estimator} gives instead a pseudo-spectrum in
which the multipoles are coupled and $E$ and $B$ are mixed, and we correct for this in
section~\ref{sec:spectra}. By the orthonormality of the vector spherical harmonics, the
mean-square proper motion and its quadrupole part are
\begin{align}
\left\langle|\bm{\mu}|^2\right\rangle &= \sum_{\ell\geq1}
   \frac{(2\ell+1)\left(\Cl{E}+\Cl{B}\right)}{4\pi} ,
\nonumber\\
\left\langle|\bm{\mu}|^2\right\rangle_{\ell=2} &= \frac{5\left(C_2^{E}+C_2^{B}\right)}{4\pi} ,
\label{eq:v2_def}
\end{align}
which we use in section~\ref{sec:normalisation} to relate the measured spectra to the
energy density of the background.

\label{sec:derived}
For display, we also use the fields that describe the local distortion of the pattern
of sources, which, as in weak lensing~\cite{Bartelmann:1999yn}, splits into a
convergence $\kappa$, a rotation $\omega$ and a shear $\gamma$. Since these are
derivatives of the same field, they follow from the coefficients by multiplication,
\begin{align}
\left(\kappa_{\ell m},\,\omega_{\ell m}\right)
 &= \tfrac{1}{2}\sqrt{\ell(\ell+1)}\;\left(\aE,\,\aB\right) ,
\nonumber\\
\left(\gamma^{E}_{\ell m},\,\gamma^{B}_{\ell m}\right)
 &= \tfrac{1}{2}\sqrt{(\ell-1)(\ell+2)}\;\left(\aE,\,\aB\right) ,
\label{eq:derived_filters}
\end{align}
in the sign convention of~\cite{Mentasti:2025unified}. These fields contain no
information beyond $\aE$ and $\aB$, and we return to $\kappa$ and $\omega$ only in
section~\ref{sec:summary}.

\subsection{Two properties of the response}
\label{sec:exact}

The analysis rests on two exact properties of the response~\eqref{eq:deflection}. The
first is that it has no power at $\ell\le1$. A tangent field has no monopole, while a
dipole would have to be built from a vector that is linear in $h_{ij}$, and the only
candidates, $h_{ij}p^j$ and $p_i h^{j}_{\ j}$, vanish by transversality and
tracelessness. This means that the two dominant non-gravitational signals, the
acceleration of the Solar System barycentre and a residual rotation of the reference
frame, which are confined to $\ell = 1$, can be projected out without any loss of
signal (section~\ref{sec:parity}).

The second property is that the response carries equal $E$- and $B$-mode power at
every multipole. For a wave propagating along $\zhat$, the spin-1 components of
Eq.~\eqref{eq:deflection} contain only $m = \pm2$, which forces
$a^E_{\ell,\pm2} = \mp i\,a^B_{\ell,\pm2}$ for any polarisation
(appendix~\ref{app:EBproof}). Since rotations mix the coefficients unitarily at fixed
$\ell$, the equality $\Cl{E} = \Cl{B}$ holds for every single plane wave\newtext{. For a
superposition of waves, the cross terms between waves need not respect it, but they
vanish on average when the phases of the waves are independent, so that
$\langle\Cl{E}\rangle = \langle\Cl{B}\rangle$ for a stochastic background. A coherent
superposition can instead move power between the two parity sectors: for instance, two
waves with the same $h_{ij}$ propagating along $\pm\phat$ in phase at the observer
produce a field that is odd under $\nhat\to-\nhat$, with only $E$ at even and $B$ at odd
multipoles (appendix~\ref{app:EBproof})}. This is the main discriminant of an astrometric search,
since a deflection derived from a scalar potential, such as the acceleration of the
barycentre, generates only $E$ modes, while instrumental effects tied to the scanning
geometry can generate $B$ modes but in general with $E\neq B$.

The angular spectrum of the response follows from the spin-2 nature of the source,
which introduces the factor
${}_2\mathcal{N}_\ell^2 = [(\ell-1)\ell(\ell+1)(\ell+2)]^{-1}$, and from the factor
$\ell(\ell+1)$ between $|\aE|^2$ and the power of the potential $W$. The two factors
together give the angular power spectrum of the response,
\begin{equation}
\Cl{} \;\propto\; \frac{1}{(\ell-1)\,\ell^2\,(\ell+1)^2\,(\ell+2)} ,
\label{eq:cl_response}
\end{equation}
in agreement with~\cite{Mentasti:2025unified,Book:2010pf}. The spectrum falls as
$\ell^{-6}$, so that the quadrupole carries $5/6$ of the total power, the octupole
$7/60$ and $\ell = 4$ only $3\%$, as we have also verified by decomposing
Eq.~\eqref{eq:deflection} numerically. This means that any astrometric measurement of a
background is dominated by the quadrupole, and that removing the multipoles up to
$\ell = 2$, as is sometimes done to suppress systematics, would discard $83\%$ of the
signal.

\subsection{From the quadrupole to \texorpdfstring{$\Omega_{\rm GW}$}{Omega\_GW}}
\label{sec:normalisation}

We describe the background as a stationary, Gaussian, isotropic and unpolarised
superposition of plane waves~\cite{Allen:1997ad,Maggiore:1999vm}, whose power per logarithmic frequency interval defines the characteristic strain,
\begin{equation}
\left\langle h_{ij}h^{ij}\right\rangle = 2\int d\ln f\ h_c^2(f) ,
\label{eq:hc_main}
\end{equation}
where the factor of two accounts for the two polarisations. Since waves of different
frequencies are uncorrelated, their contributions to the mean-square proper motion add,
and in the distant-source limit they all share the angular
spectrum~\eqref{eq:cl_response}. However, the catalogue does not contain the
instantaneous proper motion but the slope of a fit over the baseline $T$, which acts as
a filter in time (appendix~\ref{app:fivepar}). Propagating Eq.~\eqref{eq:hc_main}
through the deflection, its time derivative and the fit
(appendix~\ref{app:normalisation}), we find that the quadrupole of the catalogue proper
motions measures
\begin{equation}
\begin{aligned}
\Omega_{\rm eff} &\equiv \frac{\left\langle|\bm{\mu}|^2\right\rangle}{H_0^2}
 = \frac{6}{5}\,\frac{\left\langle|\bm{\mu}|^2\right\rangle_{\ell=2}}{H_0^2}
\\
 &= \int d\ln f\ \Omega_{\rm GW}(f)\,\mathcal{R}^2(fT) .
\end{aligned}
\label{eq:omega_eff}
\end{equation}
In terms of the measured spectra, Eq.~\eqref{eq:v2_def} gives
$\Omega_{\rm eff} = 3\,(C_2^{E}+C_2^{B})/2\pi H_0^2$, which is the quantity we bound in
section~\ref{sec:limits}. Here $H_0 = 14.76\ \muasyr$ for $h_{70} = 1$, and the response of a slope fitted over
the baseline is $\mathcal{R}(fT) = 3j_1(\pi fT)/\pi fT$, with $j_1$ the spherical
Bessel function of order one. Waves with
$fT\lesssim1/4$ are recovered to within $6\%$ as a secular drift, while faster waves
are averaged out, with $\mathcal{R} = 0.30$ at $fT = 1$ and $\mathcal{R}^2\propto f^{-4}$
at higher frequencies.

Equation~\eqref{eq:omega_eff} is therefore a bound on a weighted integral of the
spectrum, which becomes a bound on $\Omega_{\rm GW}$ at a given frequency only for a
given spectral shape. We label it with the frequency
\begin{equation}
f_c = \frac{1}{T} ,
\label{eq:fc}
\end{equation}
which is $11.35$~nHz for DR3, with $T = 34$ months, and $5.85$~nHz for DR4, with
$T = 66$ months, taking months of 30 days. For $\Omega_{\rm GW}\propto f^{2/3}$, as
expected for inspiralling supermassive black hole binaries, we find
\begin{equation}
\int d\ln f\,\left(\frac{f}{f_c}\right)^{2/3}\mathcal{R}^2(fT) = 1.035 ,
\label{eq:band_integral}
\end{equation}
or $1.032$ with the lower limit of $1$~pHz used in section~\ref{sec:frequency}. This
means that, for this spectrum, a bound on $\Omega_{\rm eff}$ is a bound on
$\Omega_{\rm GW}(f_c)$ to within $3.5\%$, and we quote our results in this form. We give
the bound for a narrow band and for other power laws in section~\ref{sec:frequency}.

\section{The data and the method}
\label{sec:pipeline}

In this section, we describe the construction of the $E$- and $B$-mode spectra of the
quasar proper motions. The analysis proceeds through the selection of the sources, the
construction of maps of the mean proper motion, the masking of the Galactic plane, the
projection of the $\ell\le1$ modes and the estimation of the spectra. Each of these
operations is applied in the same way to the data and to the simulations that we use to
calibrate them, and the only harmonic transform is that of Eq.~\eqref{eq:quadrature},
applied to the masked maps.

\subsection{The Quaia catalogue}
\label{sec:inherited}\label{sec:catalogues}

Our input is the Quaia catalogue~\cite{StoreyFisher:2023cwr}, which contains
$1\,295\,502$ quasar candidates from \textit{Gaia}~DR3 with \textit{Gaia} magnitude
$G<20.5$, selected by cross-matching with the unWISE infrared survey. Quaia propagates
the \textit{Gaia} astrometry unchanged, with positions in the International Celestial
Reference System (ICRS) at epoch J2016.0 and proper motions
$\mu_{\alpha*} = \dot\alpha\cos\delta$ and $\mu_\delta = \dot\delta$ in right ascension
$\alpha$ and declination $\delta$. We use quasars since their intrinsic transverse
motions are far below the $\muasyr$ level, so that their catalogue proper motions
consist only of measurement noise and of any coherent component. In contrast, stellar
proper motions are dominated by Galactic kinematics at $10^4$--$10^5$ times the
amplitude we are seeking, which means that each star contaminating the quasar sample
contributes a large and spatially coherent signal.

\textit{Gaia}~DR3 does not publish the time series of each source. Instead, it gives
the parameters of a five-parameter astrometric
model~\cite{Lindegren:2012agis,Lindegren:2020xqm} fitted to the along-scan measurements collected over $T = 34$ months, of which the median
Quaia source has $318$ in $37$ transits. We therefore inherit, for each source, the two
components of the proper motion, their uncertainties $\sigma_{\alpha*}$ and
$\sigma_\delta$, and their correlation coefficient $\rho_{\alpha\delta}$. Since Quaia
does not propagate the correlation coefficient, we retrieve it from the \textit{Gaia}
archive using the source identifiers. The fit acts as a filter in time, which removes the
part of the displacement that is even about the mean epoch and weights the rest by the
response $\mathcal{R}(fT)$ of section~\ref{sec:normalisation}
(appendix~\ref{app:fivepar}). In DR3 this filter is fixed by the mission, whereas with
the epoch astrometry of DR4 it becomes part of our analysis (section~\ref{sec:dr4}).

The formal uncertainties grow from a median of $0.058\,\masyr$ at $G\simeq15$ to
$0.762\,\masyr$ at $G\simeq20.4$. They also follow the scanning law, with the ratio
$\sigma_\delta/\sigma_{\alpha*}$ ranging from $0.77$ near the ecliptic to $1.20$ at
ecliptic latitudes of about $50^\circ$, which imprints large-scale structure on the
noise. Since quasars do not move, the normalised proper motions $z = \mu/\sigma$ provide
a direct test of the uncertainties. We find a standard deviation of $1.06$ and $1.07$
for the two components, with $0.5\%$ of the sources at $|z|>3$ against $0.27\%$ for a
Gaussian distribution, which means that the catalogue uncertainties are accurate to
about $7\%$.

We keep the sources with a total signal-to-noise ratio
$\mathrm{S/N} \equiv (\mu_{\alpha*}^2+\mu_\delta^2)^{1/2}/(\sigma_{\alpha*}^2+\sigma_\delta^2)^{1/2} < 2$,
which removes $3.4\%$ of the sample and leaves $1\,251\,453$ sources. For Gaussian noise
with the catalogue uncertainties the cut would remove $2.0\%$ of the sources, and the
difference is consistent with the excess scatter of $z$, so that the cut acts mainly on
outliers of the noise. However, it removes $15\%$ of the variance of the proper motions
and, since the uncertainties follow the scanning law, it could in principle imprint
large-scale structure on the maps. We show in appendix~\ref{app:robustness} that the
quadrupole changes by only $3\%$ between this cut and no cut at all, and that the
low-multipole excess discussed in section~\ref{sec:systematic} is present in both
cases.

\subsection{Map-making}
\label{sec:mapmaking}

We assign the sources to HEALPix pixels at $N_{\rm side} = 64$, each of area
$\Omega_{\rm pix} = 4\pi/N_{\rm pix}$ with $N_{\rm pix} = 12 N_{\rm side}^2$, and
combine them with the generalised least-squares mean. With
$\bm{\mu}_i = (\mu_{\alpha*,i},\mu_{\delta,i})$ and the covariance of source $i$,
\begin{equation}
\mathsf{C}_i = \begin{pmatrix}
 \sigma_{\alpha*,i}^2 & \rho_i\,\sigma_{\alpha*,i}\sigma_{\delta,i} \\
 \rho_i\,\sigma_{\alpha*,i}\sigma_{\delta,i} & \sigma_{\delta,i}^2
\end{pmatrix} ,
\label{eq:source_cov}
\end{equation}
where $\rho_i$ is its correlation coefficient, the mean proper motion of pixel $p$ and
its covariance are
\begin{equation}
\bar{\bm{\mu}}_p = \mathsf{C}_p \sum_{i \in p} \mathsf{C}_i^{-1}\bm{\mu}_i ,
\qquad
\mathsf{C}_p = \Big(\sum_{i \in p} \mathsf{C}_i^{-1}\Big)^{-1} .
\label{eq:pixel_mean}
\end{equation}
This reduces to the inverse-variance mean of each component when $\rho_i = 0$. The
correlation follows the scanning law, with a mean of $0.011$ and a root-mean-square of
$0.27$ over the sample. Since $|\rho_i|>0.5$ for $6.2\%$ of the sources, we retain it
in the pixel covariance (appendix~\ref{app:robustness}). Since the partial
sums of $\mathsf{C}_i^{-1}$ and $\mathsf{C}_i^{-1}\bm{\mu}_i$ can be accumulated
separately, the maps can also be built from chunked queries of the full \textit{Gaia}
catalogue.

\label{sec:eb}
The pixel average is signed, so that the noise averages down as $N_p^{-1/2}$ for $N_p$
sources in the pixel, while a coherent deflection survives. In contrast, a
positive-definite quantity such as $|\bm{\mu}|$ would measure only the noise. We then
convert the pixel means to the basis of section~\ref{sec:ebmodes} using
\begin{equation}
\mu_\theta = -\,\mu_{\delta} , \qquad \mu_\phi = +\,\mu_{\alpha*} ,
\label{eq:components}
\end{equation}
where the minus sign arises since $\ethat$ points south, while $\ephat$ points east as
$\mu_{\alpha*}$ does. An error in this sign would not produce any obvious failure, and
we have therefore verified the convention on fields of known content.

\subsection{The mask and the projection of the \texorpdfstring{$\ell\le1$}{l<=1} modes}
\label{sec:masking}\label{sec:parity}

We discard the pixels with fewer than five sources and apply a Galactic mask, by default
$|b|<15^\circ$ in Galactic latitude, which removes the region of strongest stellar
contamination. The resulting footprint contains $35\,891$ pixels and $1\,184\,676$
sources, and covers a fraction $f_{\rm sky} = 0.73$ of the sky. The mask breaks the
orthogonality of the vector spherical harmonics, which couples the multipoles and mixes
$E$ and $B$, and we correct for this in section~\ref{sec:spectra}. For display only, the
maps can be smoothed with a Gaussian beam of $10^\circ$ full width at half maximum,
while all the spectra are computed from unsmoothed maps.

The two dominant non-gravitational signals are confined to $\ell = 1$. The acceleration
$\bm{a}$ of the Solar System barycentre produces a secular drift of the aberration, or
glide,
\begin{equation}
\bm{\mu}_{\rm glide}(\nhat)
 = \frac{1}{c}\left[\, \bm{a} - (\bm{a}\cdot\nhat)\,\nhat \,\right]
 = \frac{1}{c}\,\nabla\!\left(\bm{a}\cdot\nhat\right) ,
\label{eq:glide}
\end{equation}
which is a pure $E$ mode, while a residual rotation of the reference frame with angular
velocity $\bm{\omega}_{\rm rot}$ produces
\begin{equation}
\bm{\mu}_{\rm rot}(\nhat) = \bm{\omega}_{\rm rot} \times \nhat ,
\label{eq:rot}
\end{equation}
which is a pure $B$ mode. Since the response to a background has no power at
$\ell\le1$ (section~\ref{sec:exact}), we fit the six $\ell = 1$ modes to the masked map
by least squares and subtract them, both for the data and for every simulation. This
removes no signal and marginalises over $\bm{a}$ and $\bm{\omega}_{\rm rot}$. We perform
the fit in pixel space, since on a cut sky setting the low-multipole pseudo-coefficients
to zero would leave dipole power that leaks into the quadrupole.

As a check, we fit the glide with the inverse pixel variances jointly with the modes up
to $\ell = 3$, as in the \textit{Gaia} determination~\cite{GaiaKlioner:2020lry}, and find
$3.9\pm0.4\ \muasyr$ towards $(\alpha,\delta) = (271^\circ,-28^\circ)$. This is in the
same direction as the $5.05\pm0.35\ \muasyr$ towards $(269^\circ,-32^\circ)$ measured by
\textit{Gaia}, although $2.2\sigma$ lower in amplitude. The fitted rotation,
$|\bm{\omega}_{\rm rot}| = 3.3$--$3.6\ \muasyr$ with an uncertainty of $0.4\ \muasyr$ per
component, is formally significant, as is the $3.12\pm0.32\ \muasyr$ found in the same
sample in~\cite{Darling:2025hdc}, even though the \textit{Gaia}-CRF3 frame is constrained
to be non-rotating~\cite{GaiaCRF3:2022}. However, that constraint is imposed on a
different set of sources and with different weights, and with our weights the full CRF3
sample gives $3.9\ \muasyr$. In any case, the rotation does not affect the bound, since
the $\ell = 1$ modes are projected out.

\subsection{Angular power spectra and noise}
\label{sec:spectra}

On the masked sky, Eq.~\eqref{eq:cl_estimator} returns pseudo-spectra, which we relate to
the true spectra with the spin-1 version of the Monte Carlo Apodised Spherical Transform
Estimator (MASTER) formalism~\cite{Hivon:2001jp},
\begin{align}
\big\langle \widetilde{C}^{E}_\ell \big\rangle
  &= \sum_{\ell'}\left[ M^{+}_{\ell\ell'}\,C^{E}_{\ell'}
                      + M^{-}_{\ell\ell'}\,C^{B}_{\ell'} \right] ,
\nonumber\\
\big\langle \widetilde{C}^{B}_\ell \big\rangle
  &= \sum_{\ell'}\left[ M^{-}_{\ell\ell'}\,C^{E}_{\ell'}
                      + M^{+}_{\ell\ell'}\,C^{B}_{\ell'} \right] .
\label{eq:master}
\end{align}
On the full sky $M^{+}_{\ell\ell'} = \delta_{\ell\ell'}$ and $M^{-}_{\ell\ell'} = 0$,
while on a cut sky $M^{-}$ describes the leakage between $E$ and $B$. Since the mask
multiplies the correlation functions of the field by its own, the coupling matrices are
integrals over the angular separation of the correlation function of the mask times
products of the spin-1 reduced Wigner functions $d^{\ell}_{1,\pm1}$~\cite{Chon:2003gx} (appendix~\ref{app:coupling}).
We compute them by Gauss--Legendre quadrature, without $3j$ symbols, and invert the
coupled system over $2\le\ell\le\ell_{\max} = 40$. On the full sky the matrices reduce
to their ideal form to $10^{-10}$, and the quadrupole changes by less than $0.2\%$ for
$\ell_{\max} = 20$, $30$ and $60$.

On a cut sky, the projection of section~\ref{sec:masking} also removes the part
of the quadrupole that overlaps with the $\ell = 1$ modes. We measure this fraction on
$2000$ simulations of a background with and without the projection, and find
$F_2 = 0.931$ in $E$ and $0.928$ in $B$. We divide the decoupled spectra by $F_\ell$ at
$\ell\le3$ only, since at higher multipoles the correction is small and depends on the
shape of the spectrum, which differs between the background, the noise and the data.
With this correction the recovered quadrupole is unbiased, at the cost of a $19\%$
increase in its scatter.

We validate the full chain on simulated skies of known spectrum, masked and processed
as the data. On $600$ skies, a white input spectrum is recovered to $0.1\%$ in $E$ and
$0.2\%$ in $B$ over $2\le\ell\le25$, and the quadrupole of the
response~\eqref{eq:cl_response} is recovered at $1.03\pm0.02$ times its input value.
We then add to $1000$ skies an $\ell = 1$ foreground with $25$, $100$ or $400$ times the
power of the quadrupole. In all three cases, the projection and the transfer correction
recover the quadrupole at $0.994\pm0.005$ times its true value, with a scatter of $17\%$
per sky from the masked modes. In contrast, without the transfer correction the
recovered value is $0.924$, and without the projection the quadrupole is biased by
factors of $2.2$, $5.9$ and $21$, respectively.

We estimate the noise spectra, $N^{E}_\ell$ and $N^{B}_\ell$, from $2000$ realisations
drawn independently in each pixel from the covariance $\mathsf{C}_p$ of
Eq.~\eqref{eq:pixel_mean},
\begin{equation}
n_{\alpha*,p} = \sigma_{\alpha*,p}\,z_1 ,
\qquad
n_{\delta,p} = \sigma_{\delta,p}\left(\rho_p\,z_1 + \sqrt{1-\rho_p^2}\,z_2\right) ,
\label{eq:noise_draw}
\end{equation}
where $\sigma_{\alpha*,p}$, $\sigma_{\delta,p}$ and $\rho_p$ follow from $\mathsf{C}_p$,
and $z_1$ and $z_2$ are independent unit Gaussian variables. The realisations are
processed through the same chain, including the projection and the transfer correction.
They contain no correlations between sources and no information beyond the catalogue
uncertainties. However, the inhomogeneous noise, the mask, the projection and the
decoupling make the resulting spectra difficult to compute analytically, and the
simulations also provide the full distribution of the noise needed in
section~\ref{sec:bound}. As a check, for uncorrelated pixels on the full sky we expect
$N_\ell = \Omega_{\rm pix}\langle(\sigma^2_{\alpha*,p}+\sigma^2_{\delta,p})/2\rangle = 0.92\ \muas^2\,\mathrm{yr}^{-2}$,
in agreement with the simulations at $\ell\ge4$, where these operations no longer
matter. At the quadrupole we find $N_2^{E} = 1.07$ and
$N_2^{B} = 1.06\ \muas^2\,\mathrm{yr}^{-2}$.

\section{A correlated systematic in the quasar proper motions}
\label{sec:systematic}

In this section, we present the measured spectra and show that, at low multipoles, they
are dominated by a correlated component that is not described by the catalogue
uncertainties. We then test whether this component can be due to a GW background using
the equality of the $E$- and $B$-mode power, and we use split maps and an independent
quasar sample to locate its origin. As we show below, the component has the symmetry
expected from errors tied to the scanning geometry of \textit{Gaia}, and it sets the
bound of section~\ref{sec:limits}.

\subsection{The measured spectra}
\label{sec:corrnoise}\label{sec:results_spectra}

\begin{figure*}[t]
\includegraphics[width=\textwidth,trim=0 136 0 0,clip]{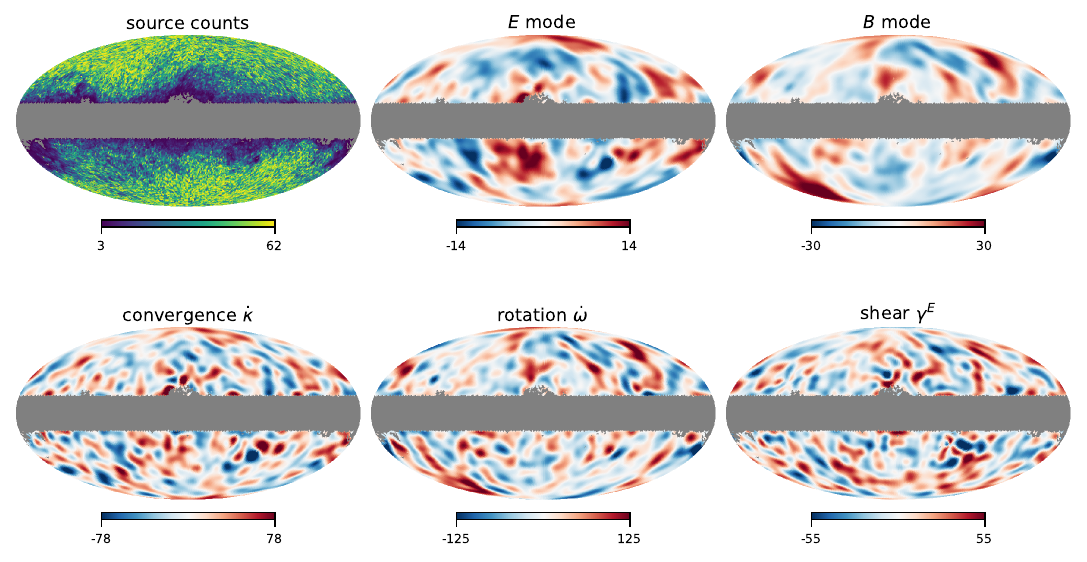}
\caption{Maps of the Quaia proper-motion field in Galactic coordinates, in the
analysis footprint (masked pixels in grey), after the $\ell\le1$ projection and with a
$10^\circ$ FWHM smoothing for display. The colour scales are clipped at the $99$th
percentile, in $\muasyr$ except for the counts.\gh{fig-maps}}
\label{fig:maps}
\end{figure*}

\begin{figure}[t]
\includegraphics[width=\columnwidth]{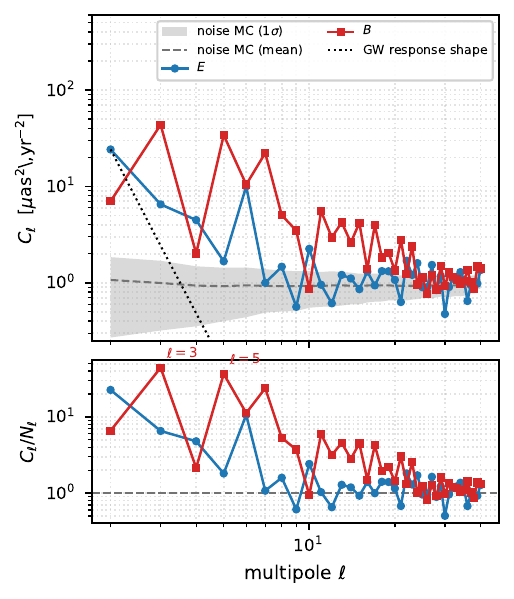}
\caption{Decoupled $E$ and $B$ spectra of the Quaia proper motions in the
configuration of the bound, with the $1\sigma$ band (grey) and the mean (dashed) of
the noise Monte Carlo, and the GW response shape~\eqref{eq:cl_response} normalised to
$C_2^{E}$ (dotted). \textit{Lower panel:} the spectra divided by the noise. Above
$\ell\sim40$ both track the noise, while below $\ell\sim10$ the excess lies in $E$ at
even and $B$ at odd multipoles, with $C_\ell^{B}/N_\ell = 44$ at $\ell = 3$ and $37$
at $\ell = 5$, against $23$ for $E$ at $\ell = 2$, rejecting $E = B$ at $3.0\sigma$
(section~\ref{sec:parity_result}).\gh{fig-spectra}}
\label{fig:vecspec}
\end{figure}

Figure~\ref{fig:maps} shows the maps of the Quaia proper-motion field on the footprint
of section~\ref{sec:masking}, and Fig.~\ref{fig:vecspec} shows the decoupled $E$ and $B$
spectra together with the noise of section~\ref{sec:spectra}. Since quasars do not move,
the comparison of the two provides a direct test of the noise model. At high multipoles
the model holds, with $C_\ell^{E}/N_\ell = 1.02$ and $C_\ell^{B}/N_\ell = 1.06$ averaged
over $40\le\ell\le60$, and $1.12$ and $1.33$ over $20\le\ell\le40$. At $\ell\le10$,
however, the measured power exceeds the noise by up to a factor of $44$, mostly in $E$
at even and in $B$ at odd multipoles. In particular, we find $C_2^{E}/N_2 = 23$ and
$C_2^{B}/N_2 = 6.6$ at the quadrupole, while $C_\ell^{B}/N_\ell = 44$, $37$ and $24$ at
$\ell = 3$, $5$ and $7$, against $C_\ell^{E}/N_\ell = 6.6$, $1.8$ and $1.1$. The excess of
$B$ at odd multipoles extends to $\ell\sim20$, since over $11\le\ell\le20$ we find
$C_\ell^{B}/N_\ell = 4.3$ at odd and $2.2$ at even $\ell$, while $C_\ell^{E}/N_\ell = 1.14$
on average.

Since the per-source uncertainties are accurate to $7\%$ (section~\ref{sec:catalogues}),
this is genuine large-scale power in the catalogue proper motions. Spatially correlated
systematics of the astrometric solution are known to populate the vector spherical
harmonics up to $\ell\sim10$~\cite{Mignard:2012ni,GaiaCRF3:2022}. In the CRF3 sample, a
fit with $\ell = 2$ and $3$ is preferred to one with $\ell = 1$ alone, with
$\ln B = 1.41\pm0.52$ and residual power at $\ell>3$~\cite{Filipello:2026joint}. A
correlated component of this kind is indistinguishable from a common signal in a
simulation with independent noise, and only the equality of $E$ and $B$ power and the
shape~\eqref{eq:cl_response} can separate it from a background. We see the same
structure in the maps. Since the excess lies mostly in $E$ at even and in $B$ at odd multipoles, the
large-scale structure of the $E$ map is mostly symmetric under $\nhat\to-\nhat$, while
that of the $B$ map is mostly antisymmetric.

\begin{figure*}[t]
\includegraphics[width=0.86\textwidth]{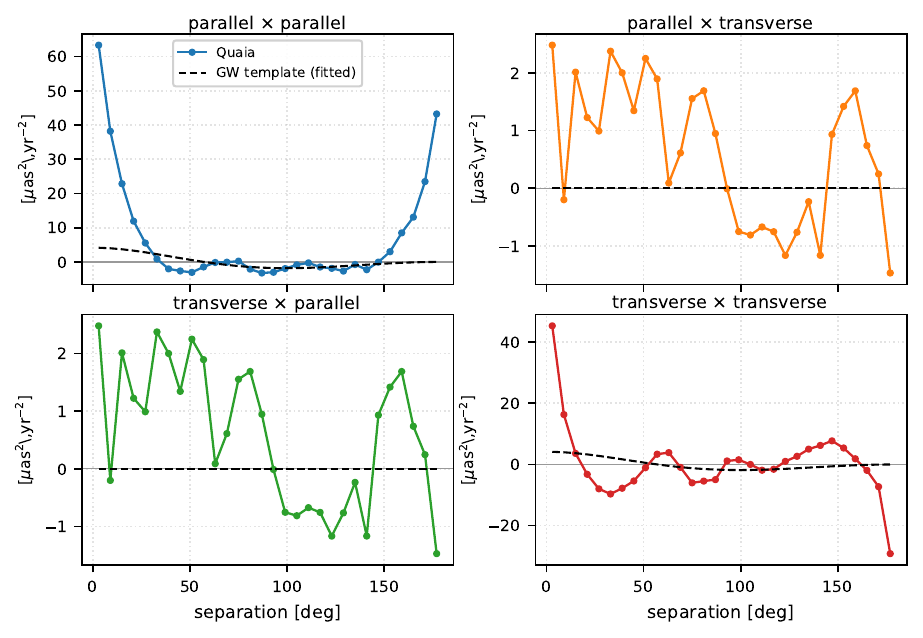}
\caption{Great-circle-aligned proper-motion correlations, inverse-variance weighted,
on the footprint of Fig.~\ref{fig:maps} after the $\ell\le1$ projection. $PP$ and
$TT$ rise below $\sim20^\circ$ and take opposite signs towards the antipode, as for a
field that is odd under the antipodal map (section~\ref{sec:parity_result}), whereas the
fitted GW template (dashed) has $PP = TT$ and vanishes at the antipode. $PT$ and $TP$
are consistent with zero.\gh{fig-corr}}
\label{fig:corr}
\end{figure*}

We find the same excess in configuration space. We compute, as functions of the angular
separation $\beta$ of two pixels, the correlations $PP$, $PT$, $TP$ and $TT$ of the
proper-motion components parallel ($P$) and transverse ($T$) to the great circle that
joins them, with inverse-variance weights for each pair. Figure~\ref{fig:corr} shows
that $PP$ and $TT$ rise steeply below $\beta\sim20^\circ$, which is the scale of the
correlated component, and take opposite signs towards the antipode, with $PP = +43$ and
$TT = -29\ \muas^2\,\mathrm{yr}^{-2}$ at $\beta = 177^\circ$. This is the signature of a
field with $\bm{\mu}(-\nhat) = -\bm{\mu}(\nhat)$, for which $PP(\pi-\beta) = PP(\beta)$
and $TT(\pi-\beta) = -TT(\beta)$, whereas a background has $PP = TT$ at every
separation. The mixed correlations $PT$ and $TP$ are consistent with zero, as required
by statistical isotropy.

\subsection{The \texorpdfstring{$E = B$}{E = B} test}
\label{sec:parity_result}\label{sec:tolerance}

Since $\Cl{E} = \Cl{B}$ holds \newtext{on average} for any \newtext{stochastic} background, whatever its spectrum, we test the
data against this hypothesis with the statistic
\begin{equation}
X^2 = \sum_{\ell=2}^{\ell_{\max}}
   \left[\frac{\ln\!\left(C_\ell^{E}/C_\ell^{B}\right)}{\sigma_\ell}\right]^{2} ,
\label{eq:parity_chi2}
\end{equation}
in which the logarithm removes the unknown amplitude of the spectrum and $\sigma_\ell$ is the
standard deviation of its terms. We obtain the null distribution and $\sigma_\ell$ from
simulated skies with
$C_\ell^{E} = C_\ell^{B} = (\widehat{C}_\ell^{E}+\widehat{C}_\ell^{B})/2$ plus noise,
processed as the data. Over $2\le\ell\le10$ we find $X^2 = 44.1$, against a null median
of $7.5$ and a $95$th percentile of $19.0$, which corresponds to $p = 2.7\times10^{-3}$
and rejects $E = B$ at $3.0\sigma$. The rejection is driven by $B$ at odd multipoles,
with $C_5^{B}/C_5^{E} = 20$ and $C_7^{B}/C_7^{E} = 22$, which deviate by $3.6\sigma$ and
$4.5\sigma$ from equality. In contrast, the quadrupole alone deviates by only $0.9\sigma$
and is consistent with a background. Truncating the sum at $\ell_{\max} = 4$, $5$, $6$
and $8$ gives $1.3$, $2.5$, $2.3$ and $3.1\sigma$, and the $22$--$26\%$ of the null skies
with a non-positive decoupled spectrum, which we discard, do not drive the result.

The quadrupole alone carries little information on the parity of the excess, since it
has only about four effective modes per parity on the observed sky,
$(2\ell+1)f_{\rm sky}\simeq3.7$. We quantify this by injecting a background together
with a contaminant that has only $E$ modes and the shape of the measured $E$ spectrum,
and by varying their power ratio at the quadrupole, $r = P_{\rm sys}/P_{\rm gw}$. Over
$2000$ realisations per value of $r$, the asymmetry
$(C_2^{E}-C_2^{B})/(C_2^{E}+C_2^{B})$ has a null scatter of $0.43$, so that it exceeds
the $95$th percentile of its null distribution in half of the realisations only
for $r>4.7$. However, the value of
$\Omega_{\rm GW}$ inferred from the total power is already biased by $10\%$ at $r = 0.2$
and by $49\%$ at $r = 1$. This means that, at the quadrupole, a contamination becomes
important at a level twenty times below that at which it can be detected, and that the
test becomes powerful only when it is combined across multipoles. In the data the
asymmetry is $0.55$, which lies within the $95$th percentile of its null distribution,
$0.69$.

The excess also has a specific structure, since the sector of $E$ at even and $B$ at odd
multipoles carries $83\%$ of the excess power $\sum_\ell(2\ell+1)(C_\ell-N_\ell)$, summed
over both parities and $2\le\ell\le10$, against $50\pm8\%$ expected for $E = B$. A
statistic targeted on this alternative is the difference between the two sectors,
\begin{equation}
D \equiv \sum_{\ell=2}^{\ell_{\max}} (2\ell+1)\,(-1)^{\ell}
   \left(\Cl{E}-\Cl{B}\right) ,
\label{eq:antipodal_D}
\end{equation}
which vanishes on average for $E = B$ and, when summed over all multipoles, gives the
correlations at the antipode, $PP = -TT = D/8\pi$. Over $2\le\ell\le10$ we find
$D = 1060\ \muas^2\,\mathrm{yr}^{-2}$, against a null scatter of
$288\ \muas^2\,\mathrm{yr}^{-2}$, and none of $2000$ null skies reaches this value in
absolute terms. This corresponds to $p<5\times10^{-4}$, or more than $3.5\sigma$, and to
$3.7\sigma$ for a Gaussian null distribution. Moreover,
$D/8\pi = 42\ \muas^2\,\mathrm{yr}^{-2}$ agrees with the value $PP = 43$ measured at
$177^\circ$ in Fig.~\ref{fig:corr}.

The mixing of $E$ and $B$ by the mask cannot produce this structure, since the
decoupling of section~\ref{sec:spectra} removes it to the percent level. The measured
ratios, $\Cl{E}/\Cl{B} = 3.4$ at $\ell = 2$ and $\Cl{B}/\Cl{E} = 6.7$ at $\ell = 3$, are
therefore not due to leakage. Finally, the $EB$ cross spectrum, which vanishes \newtext{on average} for any
parity-invariant field and for any background, even a chiral one
(appendix~\ref{app:EBproof}), is consistent with zero over $2\le\ell\le10$. The
statistic $X^2_{EB} \equiv \sum_\ell (\widehat C^{EB}_\ell/\sigma^{EB}_\ell)^2$, with
$\sigma^{EB}_\ell$ the scatter of the same null skies, is $2.9$ against a null median of
$8.0$ ($p = 0.96$), and no multipole deviates by more than $1.2\sigma$.

\subsection{Split-map tests and the CRF3 sample}
\label{sec:nulltests}

To relate the excess to the sources that carry it, we divide the catalogue into two
halves and form the sum and difference maps
\begin{equation}
\bm{\mu}_{\pm} = \tfrac{1}{2}\left(\bm{\mu}_{1} \pm \bm{\mu}_{2}\right) ,
\label{eq:splitmap}
\end{equation}
both with pixel covariance $(\mathsf{C}_{1,p}+\mathsf{C}_{2,p})/4$. A background, and any
systematic that is a fixed pattern on the sky, cancels in $\bm{\mu}_{-}$, which retains
only the noise and the part of a systematic that differs between the two halves. The
random split in Table~\ref{tab:nulltests} is consistent with noise, at $1.1\sigma$, while
the full map has an excess of a factor of $15$ in $C_2^{E}+C_2^{B}$, which shows that the
excess is a coherent pattern on the sky and that the pixel uncertainties are correct. In
contrast, the splits by magnitude, by proper-motion uncertainty and by astrometric
solution type leave residuals at $2.9\sigma$, $5.5\sigma$ and $2.6\sigma$, so that part
of the excess depends on the sources, as expected for along-scan errors whose amplitude
depends on the source or for stellar contamination, but not for a rotation of the frame.
The excess is not due to the six-parameter solutions, since the $1\,074\,349$
five-parameter solutions alone give $C_2^{E} = 25.0$ and
$C_2^{B} = 7.6\ \muas^2\,\mathrm{yr}^{-2}$, or $\Omega_{\rm GW} = 0.071$.

\begin{table}[t]
\centering
\caption{Quadrupole of the difference map~\eqref{eq:splitmap} in the split-map null
tests, and its Monte Carlo noise. The random split is the control. The solution-type split
separates five- and six-parameter solutions ($86\%$ and $14\%$ of the sample), on the
footprint where both are present ($f_{\rm sky} = 0.715$).\gh{null-tests}}
\label{tab:nulltests}
\begin{ruledtabular}
\begin{tabular}{lccc}
Split & $C_2^{E}+C_2^{B}$ & noise & excess \\
\hline
random     & $4.39$  & $2.64$ & $1.7\times$ \ \ ($+1.1\sigma$) \\
magnitude  & $12.15$ & $4.51$ & $2.7\times$ \ \ ($+2.9\sigma$) \\
precision  & $18.40$ & $4.44$ & $4.1\times$ \ \ ($+5.5\sigma$) \\
solution type & $39.01$ & $15.38$ & $2.5\times$ \ \ ($+2.6\sigma$) \\
\end{tabular}
\end{ruledtabular}
\end{table}

The \textit{Gaia}-CRF3 catalogue~\cite{GaiaCRF3:2022} allows us to separate the effect
of the astrometric solution from that of the source population, since its
$1\,614\,173$ quasars are identified by cross-matching with external catalogues of
active galactic nuclei rather than by the unWISE colours used by Quaia. Through the same
chain, it gives $C_2^{E} = 18.5$ and $C_2^{B} = 7.5\ \muas^2\,\mathrm{yr}^{-2}$, rejects
$E = B$ at $3.0\sigma$, and has $D = 1005\ \muas^2\,\mathrm{yr}^{-2}$, beyond $3.5\sigma$,
with $83\%$ of the excess in the antipodally odd sector, as for Quaia. However, CRF3
passes the three source splits, at $+0.8\sigma$, $-0.2\sigma$ and $-0.1\sigma$.

Since $70\%$ of CRF3 is contained in Quaia, the decisive test uses disjoint samples,
whose cross spectrum estimates the field common to both without a noise bias. The cross
spectrum of Quaia with the $488\,283$ CRF3 sources not in Quaia, $74\%$ of which are
fainter than $G = 20.5$, gives $D = 984\pm231\ \muas^2\,\mathrm{yr}^{-2}$ at
$N_{\rm side} = 32$, a $4.3\sigma$ detection, against $947$ for Quaia alone on the same
footprint, with $82\%$ of the power in the antipodally odd sector. At $\ell = 3$, $5$
and $7$, it gives $C_\ell^{B} = 45\pm13$, $27\pm8$ and
$19\pm6\ \muas^2\,\mathrm{yr}^{-2}$, against $41$, $31$ and $18$ for Quaia alone. The
antipodal pattern is therefore carried in full by sources that are selected differently
and lie at different magnitudes, but share the same positions on the sky, which places it
in the astrometric solution rather than in the population of Quaia. The cross spectrum
of CRF3 with the $169\,612$ Quaia sources not in CRF3 confirms this, with
$D = 848\pm328\ \muas^2\,\mathrm{yr}^{-2}$ ($2.6\sigma$). However, these sources also
have a larger quadrupole than CRF3 on the same footprint, $C_2^{E}-N_2^{E} = 79$ and
$C_2^{B}-N_2^{B} = 39$ against $21$ and $4\ \muas^2\,\mathrm{yr}^{-2}$, for a noise of
$N_2 = 25\ \muas^2\,\mathrm{yr}^{-2}$, which points to an additional contribution from
their population, such as stellar contamination, in agreement with the source splits
that Quaia fails and CRF3 passes.

\subsection{The scan geometry}
\label{sec:caveats}

The symmetry of the excess points to the scanning geometry of \textit{Gaia}. A point and
its antipode lie on the same scan circles and are crossed in opposite directions about
three hours apart. An along-scan error that is coherent over this time therefore
produces a field with $\bm{\mu}(-\nhat) = -\bm{\mu}(\nhat)$, which contains only $E$ at even and
$B$ at odd multipoles. A toy model with random scan circles and one along-scan offset per
circle reproduces this structure exactly and generates mostly $B$ modes. This shows
that such errors produce $B$ modes without GWs and without any chirality of the scanning
law, but not with $E = B$.

The sampling of the epochs provides a second route. The fit removes the part of the
time series that is even about the mean epoch only for a sampling that is symmetric
about it (appendix~\ref{sec:parity_in_time}). For $37$ epochs drawn at random, or in
groups of five a few hours apart, $14\%$ and $29\%$ of the even part enter the slope at
$fT = 1/2$, while the response~\eqref{eq:transfer} changes by less than $5\%$ for
$fT\le1/2$. Since the sampling is set by the scanning law, this spurious response
depends on the position on the sky, and it is a further candidate for the structure we
observe. We have not modelled the excess quantitatively, since this requires the
sampling of each source, which is predictable from the scanning law and will be
published with DR4. Whatever its origin, however, the pattern we observe is not a GW
background.

\section{A bound on the GW background}
\label{sec:limits}

In this section, we derive the bound on the background from the measured quadrupole,
express it as a function of frequency and spectral index, and compare it with previous
astrometric constraints. Since section~\ref{sec:systematic} showed that the quadrupole
is dominated by a systematic, we attribute the measured power entirely to the background,
which gives a conservative upper limit.

\subsection{The bound from \textit{Gaia}~DR3}
\label{sec:bound}

The decoupled quadrupole of the Quaia proper motions is
\begin{equation}
C_2^{E} = 24.2\ \muas^2\,\mathrm{yr}^{-2} ,
\qquad
C_2^{B} = 7.0\ \muas^2\,\mathrm{yr}^{-2} ,
\label{eq:c2_measured}
\end{equation}
which corresponds to a root-mean-square quadrupolar proper motion of $\vTwoBound\ \muasyr$
by Eq.~\eqref{eq:v2_def}. Attributing this power entirely to the background,
Eq.~\eqref{eq:omega_from_P2} gives the face value $\Omega_{\rm GW} = \OmegaMeas$ and
$h_c = \hcMeas$.

Since the quadrupole has only a few modes on the observed sky, the sampling variance of
the background is large, and we calibrate the limit on simulations. We process through
the full chain spin-1 skies with the response spectrum~\eqref{eq:cl_response},
together with noise realisations. Since the estimator is quadratic in the map, each
realisation gives the recovered $C_2^{E}+C_2^{B}$ for any amplitude $S$ of the background
as $S X + S^{1/2} Y + N$, where $X$, $Y$ and $N$ are the background, cross and noise
terms. Over $10^4$ realisations, $X$ is unbiased, with $\nu_{\rm eff} = 8.7$ effective
degrees of freedom compared with $2(2\ell+1)f_{\rm sky} = 7.3$, and has a $5$th
percentile $q_{05} = 0.375$. This means that the quadrupole of a background can
fluctuate low by a factor of $2.7$ on our sky. We take as the $95\%$ upper limit the
largest amplitude for which at least $5\%$ of the realisations fall below the observed
value, which in the limit of a negligible noise scatter is $(C_{\rm obs}-N)/q_{05}$,
where $C_{\rm obs}$ is the measured $C_2^{E}+C_2^{B}$. At $f_c = 11.35\ \mathrm{nHz}$, we
obtain
\begin{equation}
\Omega_{\rm GW} < \OmegaBound ,
\qquad
h_c < \hcBound .
\label{eq:our_bound}
\end{equation}
This limit makes no allowance for the systematic of section~\ref{sec:systematic}, which
adds power to the quadrupole, so that removing it would on average strengthen the bound, although on a single sky its cross term with a background could have either sign.
The bound is stable against the choices of the analysis, and varies within $0.14$--$0.20$
for pixel sizes $N_{\rm side} = 16$--$128$ and occupancy thresholds of $1$--$20$ sources
per pixel (appendix~\ref{app:robustness}).

The measurement is not limited by noise. We combine the noise simulations over
$2\le\ell\le20$ with the weighting of the response~\eqref{eq:cl_response} and obtain
the $1\sigma$ statistical floor of DR3,
\begin{equation}
\sigma(\Omega_{\rm GW}) = \OmegaFloor ,
\qquad
h_c = \hcFloor \ \ \text{at}\ 11.35\ \mathrm{nHz} ,
\label{eq:floor_dr3}
\end{equation}
which lies a factor of $28$ below the face value, or $5$ in strain, and a factor of $74$
below the $95\%$ limit. The quadrupole alone gives the same floor to $1.0\%$, since the
response falls as $\ell^{-6}$, so that the sum over multipoles is a check of the spectral
shape rather than a gain in sensitivity. The sensitivity of DR3 is therefore set by the
correlated systematic, while the few modes of the quadrupole limit the precision with
which the amplitude of a detected background could be measured, through the $63\%$
cosmic variance of $C_2$.

\subsection{The bound against frequency and spectral index}
\label{sec:frequency}

Equation~\eqref{eq:our_bound} is equivalent to the bound $\Omega_{\rm eff} < \Omega_{\rm lim} = 0.178$
on the integral~\eqref{eq:omega_eff}, which we now translate into bounds for other
spectra. A background confined to a narrow band around $f$ is bounded by
\begin{align}
\Omega_{\rm GW}(f) &< \frac{\Omega_{\rm lim}}{\mathcal{R}^2(fT)} ,
\nonumber\\
h_c(f) &< \left(\frac{3\Omega_{\rm lim}}{2}\right)^{1/2}\frac{H_0}{\pi f\,|\mathcal{R}(fT)|} ,
\label{eq:omega_narrow}
\end{align}
where we have used Eq.~\eqref{eq:omega_hc}. Below $1/T$ the response is flat, so that
$\Omega_{\rm GW}(f) < 0.18$ and $h_c\propto f^{-1}$, from $h_c < 3.8\times10^{-10}$ at
$1$~nHz to $3.7\times10^{-7}$ at $1$~pHz. The bound extends down to $f\sim10^{-17}$~Hz,
where the GW wavelength approaches the distance to the quasars and the distant-source
limit of Eq.~\eqref{eq:deflection} fails. At $f_c$, in contrast, the narrow-band bound is
$\Omega_{\rm GW} < 1.9$, which is weaker than Eq.~\eqref{eq:our_bound} by a factor of
$\mathcal{R}^{-2}(1) = 11$, since the latter assumes a spectrum that extends below $f_c$,
where the response is close to unity. This difference must be kept in mind when our
result is compared with constraints from pulsar timing at the same frequency.

\begin{figure}[t]
\includegraphics[width=\columnwidth]{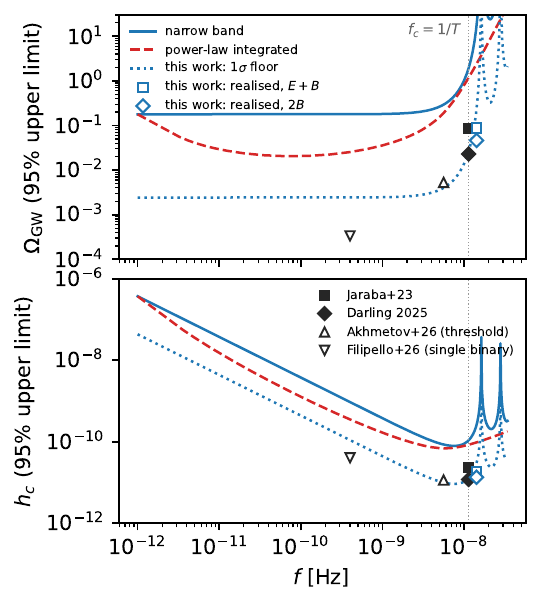}
\caption{The DR3 upper limits at $95\%$ confidence on $\Omega_{\rm GW}$ (upper panel)
and $h_c$ (lower panel) for a narrow band, Eq.~\eqref{eq:omega_narrow} (solid), and the
power-law-integrated curve, Eq.~\eqref{eq:omega_PI} (dashed). Below $f_c = 1/T$ (dotted
line) the response is flat, while above it the narrow-band bound diverges at the zeros
of $j_1$. The black points are published astrometric results, namely the limits on the
realised quadrupole power from~\cite{Jaraba:2023djs,Darling:2025hdc} at $f_c$ and
without sampling variance (filled), the detection threshold
from~\cite{Akhmetov:2026gaia} for $\mathrm{S/N} = 3$ and $f < 1/2T$, and the joint
astrometric and binary-pulsar limit on a single binary from~\cite{Filipello:2026joint},
shown as the equivalent $h_c = h_0/(5/2)^{1/2}$ of Eq.~\eqref{eq:h0_equiv} (open), all
converted with Eq.~\eqref{eq:omega_hc}. The blue open points are our limits built as
in~\cite{Jaraba:2023djs,Darling:2025hdc}, from $E+B$ and $2B$
(Table~\ref{tab:constructions}), and the dotted curve is our $1\sigma$ statistical
floor, Eq.~\eqref{eq:floor_dr3}, for a narrow band, to be compared with the
sensitivities in~\cite{Akhmetov:2026gaia,Filipello:2026joint}.\gh{fig-frequency}}
\label{fig:frequency}
\end{figure}

For a power law $\Omega_{\rm GW} = \Omega_c\,(f/f_c)^{n}$ above a frequency $f_{\min}$,
the bound becomes
\begin{equation}
\Omega_c < \frac{\Omega_{\rm lim}}{I(n)} ,
\qquad
I(n) = \int_{f_{\min}} d\ln f\,\left(\frac{f}{f_c}\right)^{n}\mathcal{R}^2(fT) .
\label{eq:omega_tilt}
\end{equation}
The integral is finite for $n<4$, since $\mathcal{R}^2$ averages to $9/2(\pi fT)^4$
above $1/T$, and Eq.~\eqref{eq:band_integral} is the case $n = 2/3$. We take
$f_{\min} = 1$~pHz, which can only weaken the bound and is immaterial for $n\gtrsim1/2$.
Table~\ref{tab:tilt} gives the bound for a flat spectrum, for inspiralling binaries with
$n = 2/3$, for the best fit of the PTA data with $\gamma\simeq3.2$, i.e.\
$n = 5-\gamma\simeq1.8$, and for a causal tail with $n = 3$. For $n = 1.8$ the bound on
$\Omega_{\rm GW}(f_c)$ is four times weaker than Eq.~\eqref{eq:our_bound}, and $8\%$ of
$I(n)$ comes from $f > 1/T$, where the continuum response~\eqref{eq:transfer} is least
accurate for the real sampling (section~\ref{sec:dr4_sim}). The envelope of the excluded
power laws,
\begin{equation}
\Omega_{\rm PI}(f) = \max_{n}\ \frac{\Omega_{\rm lim}}{I(n)}\left(\frac{f}{f_c}\right)^{n} ,
\label{eq:omega_PI}
\end{equation}
taken over $-1\le n\le3.9$, is the power-law-integrated curve of~\cite{Thrane:2013oya},
so that any power law tangent to it is excluded at $95\%$ confidence. As shown in
Fig.~\ref{fig:frequency}, it lies below the narrow-band bound by up to a factor of nine,
at $f\sim0.1$~nHz.

Our bound can also be compared with limits on individual binaries. At $0.4$~nHz,
Eq.~\eqref{eq:omega_narrow} gives $h_c < 9.3\times10^{-10}$. For a single circular
binary averaged over inclination, $\langle h_{ij}h^{ij}\rangle = 4h_0^2/5$, so that the
same mean-square deflection corresponds to
\begin{equation}
h_0 = \left(\tfrac{5}{2}\right)^{1/2} h_c < 1.5\times10^{-9} .
\label{eq:h0_equiv}
\end{equation}
This is weaker than the limit $h_0\le6.4\times10^{-11}$ obtained in~\cite{Filipello:2026joint}
from the joint likelihood of quasar proper motions and binary-pulsar orbital decay.
However, that analysis fits a deterministic template with white noise, while our bound
attributes the whole quadrupole, including the correlated component, to the background
and includes its sampling variance. In fact, our statistical
floor~\eqref{eq:floor_dr3} corresponds to $h_0\simeq1.7\times10^{-10}$ at $0.4$~nHz,
which is comparable with the \textit{Gaia}-only sensitivity of~\cite{Filipello:2026joint}
and two to three times weaker than their joint limit.

\begin{table}[t]
\centering
\caption{The DR3 bound for power-law spectra
$\Omega_{\rm GW} = \Omega_c\,(f/f_c)^{n}$ above $1$~pHz, from Eq.~\eqref{eq:omega_tilt}
with $\Omega_{\rm lim} = 0.178$ and $f_c = 11.35$~nHz. The third column is the share of $I(n)$ from
$f > 1/T$.\gh{tab-tilt}}
\label{tab:tilt}
\begin{ruledtabular}
\begin{tabular}{lcccc}
$n$ & $I(n)$ & $f > 1/T$ & $\Omega_c <$ & $h_c(f_c) <$ \\
\hline
$0$   & $8.67$  & $0.1\%$  & $0.021$ & $1.1\times10^{-11}$ \\
$2/3$ & $1.032$ & $1.4\%$  & $0.17$  & $3.2\times10^{-11}$ \\
$1$   & $0.600$ & $2.7\%$  & $0.30$  & $4.3\times10^{-11}$ \\
$1.8$ & $0.263$ & $8.0\%$  & $0.68$  & $6.4\times10^{-11}$ \\
$2.4$ & $0.182$ & $15.8\%$ & $0.98$  & $7.7\times10^{-11}$ \\
$3$   & $0.152$ & $30.0\%$ & $1.2$   & $8.4\times10^{-11}$ \\
\end{tabular}
\end{ruledtabular}
\end{table}

\subsection{Comparison with previous constraints}
\label{sec:comparison}

Previous analyses of the same data bound the power of the quadrupole realised on our sky,
with the measurement noise as the only uncertainty and without the sampling variance of
the background. In Table~\ref{tab:constructions}, we apply their constructions to our
data. Attributing all the quadrupole power to the background, as in~\cite{Jaraba:2023djs},
we obtain $0.088$, against their $h_{70}^2\,\Omega_{\rm GW}\lesssim0.087$, while twice the
$B$-mode power, as in~\cite{Darling:2025hdc}, gives $0.046$, against their $0.023$.
Including the sampling variance raises these limits by factors of $2.0$ and $3.0$,
respectively. In terms of the root-mean-square quadrupolar proper motion, the published
limits correspond to $3.97$, $2.09$ and $2.04\ \muasyr$ for the \textit{Gaia} and VLBI
analyses of~\cite{Jaraba:2023djs} and for~\cite{Darling:2025hdc}. All of them lie below
the amplitude of the glide, $5.05\ \muasyr$, which makes the projection of the $\ell = 1$
modes essential.

The agreement with~\cite{Jaraba:2023djs} for the total power is a coincidence. Their best
fit, $\Omega_{\rm GW} = 0.040\pm0.017$, lies a factor of $1.7$ below our face value, as
does the value of $0.042$ from the total quadrupole in~\cite{Darling:2025hdc}, since both
analyses fit only $\ell\le2$ on the unmasked footprint, which on the steep excess of
section~\ref{sec:corrnoise} gives a smaller quadrupole than our decoupled estimate. We
find $(5C_2^B)^{1/2} = 5.9\ \muasyr$ in $B$ against $3.9\pm0.9\ \muasyr$
in~\cite{Darling:2025hdc}, and $11.0$ against $8.9\pm0.9\ \muasyr$ in $E$. With their
choices, namely five-parameter solutions with $\mathrm{S/N} < 4$, no Galactic mask,
inverse-variance weights, and the $\ell = 1$ modes fitted and subtracted before
$\ell = 2$, a fit to the individual sources gives $4.1\pm0.8$ in $B$ and
$9.7\pm0.9\ \muasyr$ in $E$, which reproduces their values. The difference in $B$ comes
mostly from the Galactic mask and from the sequential fit, which lets the $\ell = 1$
modes absorb part of the quadrupole, each at about $1\sigma$.

The $B$-mode quadrupole is, however, a fragile quantity. At fixed data, it ranges over
$3.9$--$7.5\ \muasyr$ as the maximum multipole of the fit goes from $2$ to $8$, through
the coupling of the cut sky to the large $\ell = 3$ $B$ mode, and over $3.7$--$7.0\
\muasyr$ with the pixelisation (appendix~\ref{app:robustness}). The limit from twice
the $B$-mode power therefore depends on the details of the analysis by up to a factor of
three, which is why we base our bound on the total power. The further bound
$h_{70}^2\,\Omega_{\rm GW} \le 0.0096$ at $f = 1\,\mathrm{yr}^{-1}$ obtained
in~\cite{Darling:2025hdc} from a Hellings--Downs correlation of the $64\,879$ quasars
with proper motions below $100\ \muasyr$ relies on a cut that also removes part of any
coherent signal. In the simulations of~\cite{Akhmetov:2026gaia}, this cut underestimates
the strain by a factor of about $4.5$.

The VLBI limit of~\cite{Jaraba:2023djs}, $0.024$, is comparable with the \textit{Gaia}
limits although it uses $\sim10^{3}$ instead of $\sim10^{6}$ sources, so that neither is
limited by the noise of the individual sources. In fact, the \textit{Gaia} limits lie
factors of $10$--$36$ above the DR3 floor~\eqref{eq:floor_dr3}, which confirms that the
present astrometric bounds are limited by systematics rather than by photon noise. Our
own estimators show the same effect, since the template fit to $PP$ and $TT$
(Fig.~\ref{fig:corr}) gives $\Omega_{\rm GW} = 0.038$, and the sum over
$2\le\ell\le9$ gives $0.58$, against $0.064$ from $\ell = 2$ alone, all with the noise
subtracted. For a background the three agree in expectation
(appendix~\ref{app:normalisation}), and their disagreement by up to a factor of fifteen
shows again that the measured spectrum does not have the shape of the response.

Finally, the analyses quote their bounds at different frequencies, below
$1/2T = 5.6\ \mathrm{nHz}$ in~\cite{Akhmetov:2026gaia}, below
$\sim1/T$ in~\cite{Jaraba:2023djs,Darling:2025hdc}, and at
$f_c = 1/T = 11.35\ \mathrm{nHz}$ here. None of these choices is a sharp cutoff, since
the response is $0.30$ at $fT = 1$ and the proper motion falls only as $1/f$ above it,
so that all these bounds apply to the weighted integral~\eqref{eq:omega_eff}, labelled
at different frequencies. At $5.6\ \mathrm{nHz}$, our floor corresponds to
$h_c\simeq8\times10^{-12}$, which is consistent with the detection threshold of
$h_c\simeq1.15\times10^{-11}$ found in~\cite{Akhmetov:2026gaia} for a signal-to-noise
ratio of three, and with their rescaling of the uncertainties by $0.3$ for DR4 it
becomes $2.4\times10^{-12}$, against their $\sim3\times10^{-12}$.

\begin{table}[t]
\centering
\caption{Upper limits on $\Omega_{\rm GW}$ at $95\%$ confidence from the
\textit{Gaia}~DR3 quasar quadrupole. The first two rows use the constructions
of~\cite{Jaraba:2023djs,Darling:2025hdc}, which bound the power realised on our
sky, while the last two include the sampling variance of a background, as in
Eq.~\eqref{eq:our_bound}. $E+B$ attributes all the quadrupole power to the
background, and $2B$ twice the $B$-mode power.\gh{limits-table}}
\label{tab:constructions}
\begin{ruledtabular}
\begin{tabular}{lcc}
Construction & This work & Literature \\
\hline
$E+B$, realised power        & $0.088$ & $0.087$~\cite{Jaraba:2023djs} \\
$2B$, realised power         & $0.046$ & $0.023$~\cite{Darling:2025hdc} \\
$2B$, with sampling variance  & $0.141$ & --- \\
$E+B$, with sampling variance & $0.18$  & --- \\
\end{tabular}
\end{ruledtabular}
\end{table}

\section{A forecast for \textit{Gaia}~DR4}
\label{sec:dr4}

\textit{Gaia}~DR4 will publish the epoch astrometry of each source, so that the fit
that produces the proper motions becomes part of our analysis, while every step from
the selection of the sources onwards is unchanged. In this section, we forecast its
sensitivity with a simulator of the epoch astrometry, which we calibrate on the DR4
pre-release and validate by reproducing DR3. The baseline grows to $T\simeq66$ months,
which moves $f_c$ to $5.85\ \mathrm{nHz}$. Beyond the gain in sensitivity, the epoch data
will allow us to modify or omit the fit and to verify the response~\eqref{eq:transfer}.
They will also allow us to recover the half of the time domain removed by the catalogue
fit, and to carry out the angular analysis of section~\ref{sec:response} frequency by
frequency~\cite{Mentasti:2025unified}.

\subsection{The simulator and its validation}
\label{sec:dr4pre}\label{sec:dr4pre_direct}\label{sec:dr4pre_sim}\label{sec:dr4_validate}

In June 2026, the \textit{Gaia} collaboration released the DR4 epoch astrometry of twelve
sources~\cite{GaiaDR4pre:2026}. For every transit through a field of view, the release
gives the along-scan centroids measured on the sky-mapper and on the nine astrometric
charge-coupled devices (CCDs). It also gives their times, scan angles and uncertainties,
together with the flags of the Astrometric Global Iterative Solution (AGIS). Three of the sources are
CRF3 quasars contained in Quaia, with $G = 19.8$, $19.9$ and $20.5$. We fit the
five-parameter model to their CCD abscissae with the reference
implementation~\cite{GaiaSupdate:2026}. The unit-weight errors are $0.96$--$0.98$ for the
quasars and $0.93$--$1.19$ for the single stars, and the quasar proper motions are
consistent with zero, at $0.5$, $1.5$ and $0.7\sigma$.

Our simulator reproduces these data. Its attitude model follows the nominal scanning
law, including a month of scanning of the ecliptic poles and the reversal of the
precession in 2019. We fit it to the pre-release, so that it predicts $98.8\%$ of the
real transits to within two minutes. We resample its instrument model from the
pre-release, including a per-transit excess of $0.02$~mas common to the sources in the
same field of view. This excess brings the unit-weight error of the stars at $G\simeq14$ to the
observed value of $1.09$. The simulator writes the along-scan abscissae of every CCD in
the format of the pre-release, which the reference reduction reads unchanged. For the
twelve sources, it gives the number of transits to within a few percent, and
proper-motion uncertainties between $0.95$ and $1.08$ times the real ones for the single
stars and $10\%$ smaller for the quasars.

As a further test, we end the simulated data in May 2017 and reproduce DR3 for the
$1\,251\,453$ selected Quaia sources. The median number of transits is $39$, against
$37$ matched transits in the catalogue, and the proper-motion uncertainties are $0.88$
times the published ones, with $68\%$ of the sources between $0.66$ and $1.06$. The
root-mean-square correlation of the two components is $0.25$, against $0.27$. Through the
chain of section~\ref{sec:pipeline}, the mean pixel uncertainty is $53.5$ against
$55.9\ \muasyr$, the noise quadrupole is $N_2^{E} = 0.97$ and
$N_2^{B} = 0.93\ \muas^2\,\mathrm{yr}^{-2}$ against $1.07$ and $1.06$, and the floor is
$2.2\times10^{-3}$ against $\OmegaFloor$. The DR3 uncertainties include calibration
errors that the DR4 instrument model does not, so that the simulator is optimistic by
about $10\%$ in noise power for DR3 and by about $20\%$ for the pre-release quasars,
whose uncertainties are $10\%$ too small, and we read the DR4 forecast with this margin.

\subsection{The proper motions and the response}
\label{sec:dr4_what}\label{sec:dr4_sim}\label{sec:dr4_common}

For every Quaia source, the simulator produces the along-scan abscissa of each transit
at the times and scan angles given by the scanning law, and fits the five-parameter
model to them. This gives the two components of the proper motion, their uncertainties
and their correlation, which is set by the distribution of the scan angles. For
$n_{\rm ep}$ transits at times $t_e$, with $e = 1,\dots,n_{\rm ep}$, the slope of component $c\in\{\alpha*,\delta\}$ has
an uncertainty (appendix~\ref{app:fivepar})
\begin{equation}
\sigma_{\mu,c} \simeq \frac{\sigma_{{\rm ep},c}}{\sqrt{S_{tt}}} ,
\qquad
S_{tt} \equiv \sum_{e=1}^{n_{\rm ep}} \left(t_e-\bar t\right)^2 \simeq \frac{n_{\rm ep}T^2}{12} ,
\label{eq:sigma_ep}
\end{equation}
where $\sigma_{{\rm ep},c}$ is the effective per-transit uncertainty of that component
and $\bar t = n_{\rm ep}^{-1}\sum_e t_e$ is the mean epoch, close to the reference
epoch of the catalogue, J2016.0 for DR3.
At fixed cadence, $n_{\rm ep}\propto T$, so that $\sigma_\mu\propto T^{-3/2}$, which gives
a factor of $0.37$ from DR3 to DR4~\cite{Filipello:2026joint}. We find that the DR4
uncertainties of the twelve pre-release sources follow this scaling to within $10\%$,
with ratios of $0.88\pm0.07$ for the quasars and $0.91\pm0.06$ for the single stars.
These sources have $70$ transits on average, against $77$ for the median simulated Quaia
source.

We inject the background as quadrupolar spin-1 fields with $E = B$ at the frequencies
$f_k = k/T$, projected on the scan direction of each transit, and normalised so that their
slope over evenly spaced epochs gives the injected $\Omega_{\rm GW}$. The response of the
real sampling is then part of the recovered value. At PTA amplitudes, the signal is
$10^{3}$--$10^{4}$ times below the noise of a single source and appears only in the
correlations between many sources. From the fitted proper motions onwards, we apply the
chain of section~\ref{sec:pipeline} unchanged and with the same code.

The real sampling modifies the response to the background. For irregular epochs, the
least-squares slope is not orthogonal to the harmonics above $1/T$, so that the
transfer function falls as $|\mathcal{R}|^2\propto f^{-2}$ instead of the $f^{-4}$ of
Eq.~\eqref{eq:transfer}. We quantify this by injecting the background without noise into
the simulated epochs of $2\times10^{5}$ Quaia sources and comparing with the same
background on evenly spaced epochs. For equal power in every harmonic, the irregular
sampling gives $4.4$ times the mean-square proper motion source by source, but only
$0.56$ times the quadrupole. This is because the aliased power depends on the sampling of
each source, and hence on its position, so that it spreads over all multipoles. For
$h_c\propto f^{-2/3}$, the quadrupole is $0.95$ times that of even sampling, so that the
response of Eq.~\eqref{eq:omega_eff} holds to $5\%$ for the background of supermassive
black hole binaries.

\subsection{The forecast}
\label{sec:dr4_gain}\label{sec:dr4pre_chain}

We simulate the epoch astrometry of the $1\,251\,453$ Quaia sources over the DR4
baseline and process the simulated catalogue through the chain of
section~\ref{sec:pipeline}. The median source has $77$ transits and proper-motion
uncertainties of $127$ and $118\ \muasyr$ in right ascension and declination, and the
mean pixel uncertainty decreases from $55.9$ in DR3 to $17.9\ \muasyr$. The noise
quadrupole decreases by a factor of ten, to $N_2^{E} = 0.109$ and
$N_2^{B} = 0.105\ \muas^2\,\mathrm{yr}^{-2}$, and at $f_c = 5.85\ \mathrm{nHz}$ we obtain
the statistical sensitivity
\begin{equation}
\sigma(\Omega_{\rm GW}) = \OmegaFour ,
\qquad
h_c = \hcFour \ \ \text{at}\ 5.85\ \mathrm{nHz} .
\label{eq:forecast_dr4}
\end{equation}
Correcting for the optimism of the simulated noise power, $10$--$20\%$, gives
$2.6$--$2.9\times10^{-4}$, while rescaling the DR3 floor~\eqref{eq:floor_dr3} by $0.37^2$, which
assumes evenly spaced epochs, gives $3.3\times10^{-4}$. The gain over DR3 is a factor of
ten in $\Omega_{\rm GW}$ but only $1.6$ in $h_c$, since the band moves down by a factor of
$1.9$. However, for $h_c\propto f^{-2/3}$ the signal is $1.6$ times larger at
$5.85\ \mathrm{nHz}$, which gives a net gain of $2.5$ in amplitude and $6.4$ in power. A
quasar sample twice the size of Quaia would halve $\sigma(\Omega_{\rm GW})$, since the
noise spectrum scales as the inverse of the number of sources.

We verify the forecast with and without a background. Without a background, the decoupled
quadrupole has $C_2^{E}/N_2^{E} = 1.7$ and $C_2^{B}/N_2^{B} = 0.7$, and the
noise-subtracted amplitude, $1.1\times10^{-4}$, is a $0.5\sigma$ fluctuation. Injecting
$\Omega_{\rm GW} = 3\times10^{-3}$, about twelve times the floor, with
$h_c\propto f^{-2/3}$, the chain recovers $1.9\times10^{-3}$, against $2.8\times10^{-3}$
expected from the response of the real sampling. This lies within the scatter of the
quadrupole for a single realisation, $(2/\nu_{\rm eff})^{1/2} = 48\%$, while on average
the chain is unbiased at the percent level (section~\ref{sec:spectra}).

Equation~\eqref{eq:forecast_dr4} is a statistical floor, since the simulated noise is
independent between sources and contains no correlated component. If the systematic of
section~\ref{sec:systematic} kept its DR3 amplitude, it would exceed the DR4 noise at the
quadrupole by about two orders of magnitude. Even if it decreased with the baseline as the
noise does, it would remain about twenty times larger. This means that the reduction
of the correlated component, rather than the number of sources, determines whether
Eq.~\eqref{eq:forecast_dr4} can be reached. Even then, the forecast lies a factor of
$\sim3\times10^{2}$ in strain above a background with the PTA amplitude, which at
$5.85\ \mathrm{nHz}$ has $h_c = 7.4\times10^{-15}$ and $\Omega_{\rm GW} = 2.4\times10^{-9}$.
DR4 will therefore not detect the background of supermassive black hole binaries.
However, it will constrain louder backgrounds independently of pulsar timing, reach
higher frequencies with the epoch data, and, if the systematic is controlled, turn the
$E = B$ test into a quantitative one.

\section{Conclusions}
\label{sec:summary}

We have derived a bound on the nanohertz GW background from the proper motions of the
Quaia quasars in \textit{Gaia}~DR3. We decomposed the proper-motion field into $E$ and
$B$ modes with a single spin-1 harmonic transform and projected out the $\ell\le1$
modes, which contain the glide and the rotation of the frame but no signal. We then
decoupled the spectra of the masked sky with the spin-1 MASTER formalism. Calibrating the limit on
simulations that include the sampling variance of the quadrupole, we find
$\Omega_{\rm GW} < \OmegaBound$ and $h_c < \hcBound$ at $95\%$ confidence for
$f_c = 11.35$~nHz. When we construct the limits as in previous analyses, as bounds on the
quadrupole power realised on our sky, our data give $0.088$ and $0.046$, against the
published $0.087$ and $0.023$. For a narrow band below $1/T$ the bound on
$\Omega_{\rm GW}$ is flat down to $\sim10^{-17}$~Hz, while for the spectrum preferred by
the PTA data it is four times weaker at $f_c$.

We have shown that this bound is set by a correlated systematic rather than by noise.
The measured quadrupole lies a factor of $28$ above the statistical floor, and the
excess violates the equality of the $E$- and $B$-mode power, which holds for any
background, at $3.0\sigma$. The excess lies in $E$ at even and in $B$ at odd multipoles,
at more than $3.5\sigma$, which is the signature of a pattern that is odd under the
antipodal map, such as along-scan errors coherent over a scan circle. A random split of
the catalogue is consistent with noise, while the splits by magnitude, precision and
solution type are not. The same antipodal pattern, with the same amplitude, is carried
by the disjoint \textit{Gaia}-CRF3 sources outside Quaia, which places it in the
astrometric solution, while the Quaia sources outside CRF3 add a quadrupole of their own,
possibly from stellar contamination. This also means that all present astrometric bounds
on the background are limited by systematics, since they lie factors of $10$--$36$ above
the DR3 floor. In addition, the limits based on the $B$-mode quadrupole alone depend
strongly on the details of the analysis.

We have also forecast the sensitivity of \textit{Gaia}~DR4 with a simulator of the epoch
astrometry, which we calibrated on the DR4 pre-release and which reproduces the DR3
noise to about $10\%$. We find a statistical sensitivity of
$\sigma(\Omega_{\rm GW}) = \OmegaFour$ and $h_c = \hcFour$ at $5.85$~nHz. However, this
assumes that the noise is independent between sources, and the systematic we found in
DR3 does not average down with the number of sources. At its DR3 amplitude it would
exceed the DR4 noise at the quadrupole by about two orders of magnitude, so that its
reduction, rather than the size of the quasar sample, determines whether the forecast can
be reached. Even then, DR4 will not detect a background with the amplitude measured by
PTAs, although it will constrain louder backgrounds independently of pulsar timing.
Table~\ref{tab:summary} collects the results of the two analyses.

\begin{table*}[t]
\centering
\caption{Results for \textit{Gaia}~DR3 and Quaia
(sections~\ref{sec:pipeline}--\ref{sec:limits}) and for the DR4 forecast on a simulated
sky (section~\ref{sec:dr4}). Limits are at $95\%$ confidence and floors at $1\sigma$,
and dashes mark quantities that do not apply.}
\label{tab:summary}
\begin{ruledtabular}
\begin{tabular}{lcc}
 & DR3 (Quaia) & DR4 (simulated) \\
\hline
$T$; $f_c = 1/T$ & $34$ months; $11.35$~nHz & $66$ months; $5.85$~nHz \\
Sources & $1\,184\,676$ & $1\,184\,676$ \\
$N_2^{E}$, $N_2^{B}$ [$\muas^2\,\mathrm{yr}^{-2}$] & $1.07$, $1.06$ & $0.109$, $0.105$ \\
Floor $\sigma(\Omega_{\rm GW})$ & $\OmegaFloor$ & $\OmegaFour$\,\footnotemark[1] \\
Floor in $h_c$ at $f_c$ & $\hcFloor$ & $\hcFour$ \\
$C_2^{E}$, $C_2^{B}$ [$\muas^2\,\mathrm{yr}^{-2}$] & $24.2$, $7.0$ & $1.7\,N_2^{E}$, $0.7\,N_2^{B}$ \\
Face value $\Omega_{\rm GW}$ & $\OmegaMeas$ & --- \\
Limit on $\Omega_{\rm GW}(f_c)$, $h_c(f_c)$ & $\OmegaBound$, $\hcBound$ & --- \\
Realised-power limits, $E+B$ and $2B$ & $0.088$, $0.046$ & --- \\
Limit for $\Omega_{\rm GW}\propto f^{1.8}$; narrow band, $f\ll1/T$ & $0.68$, $0.18$ & --- \\
$E = B$ rejected, $X^2$ and $D$ & $3.0\sigma$, $>3.5\sigma$ & --- \\
Recovered $\Omega_{\rm GW}$ for $3\times10^{-3}$ injected & --- & $1.9\times10^{-3}$ \\
$\sigma_\mu$ of the pre-release quasars, measured/predicted & --- & $0.88\pm0.07$ \\
\end{tabular}
\end{ruledtabular}
\footnotetext[1]{$2.6$--$2.9\times10^{-4}$ after correcting for the $10$--$20\%$
optimism of the simulated noise power.}
\end{table*}

The analysis can be extended in several directions. A likelihood over the vector
spectra, with a joint model of the two parities in which $E = B$ enters as a prior, would
replace the simulation-calibrated limit used here. Null distributions built from the
data, by random sign flips of the proper motions and permutations of the source
positions~\cite{Filipello:2026joint}, would calibrate the limit and the parity tests
without assuming Gaussian noise. The origin of the excess can be tested further with the
templates of the Quaia selection function~\cite{StoreyFisher:2023cwr}, by correlating
$\kappa$ and $\omega$ with the \textit{Gaia} depth, which traces the scanning law, with
the stellar density and with the dust. Similarly, masking the Magellanic Clouds, around
which residual stars give mean proper motions of about $9\ \muasyr$, and repeating the
analysis on the cleaner $G < 20.0$ sample would test the contribution of stellar
contamination.

The most important extension, however, is an empirical model of the correlated
component. For the antipodal structure found here, such a model requires the epoch
sampling of each source, which is predictable from the scanning law and will be published
with DR4. Fitted to DR3 and injected into our simulator, it would give the sensitivity of
DR4 in the presence of the systematic. The DR4 epoch astrometry will also recover the
half of the time domain that the catalogue fit removes (appendix~\ref{sec:parity_in_time}),
and allow a joint temporal and angular analysis~\cite{Mentasti:2025unified}. Such an
analysis would be sensitive to the circular polarisation of the background, which is
invisible in a single-epoch map (appendix~\ref{app:EBproof}). The epoch astrometry
will also allow the deflections to be correlated directly with the timing residuals of
pulsar timing arrays, using the overlap reduction functions of the joint
response~\cite{Mihaylov:2018uqm,Inomata:2024kfm,Mentasti:2025unified}. Since the
systematics of the two experiments are unrelated, such a cross-correlation would test a
common gravitational origin of the two signals without being biased by either, although
their noise would still limit its sensitivity. We leave this for future work.

\begin{acknowledgments}
GM acknowledges support from the ANR grant AAPG2024 PRC - GalaxyFIT.
The code was written with extensive help from Claude Opus 5.5 (Anthropic), used
through Claude Code under the authors' direction, and the model also helped draft and
proofread the text and search the literature. The authors reviewed the code, checked all
references against the original papers, and take full responsibility for the content of
the paper.
\end{acknowledgments}

\appendix

\section{Equal \texorpdfstring{$E$}{E}- and \texorpdfstring{$B$}{B}-mode power}
\label{app:EBproof}

In this appendix, we show that the response to a single plane wave has equal $E$- and
$B$-mode power at every multipole, and that the $EB$ spectrum of an instantaneous map
vanishes \newtext{on average} for any background. For a wave propagating along $\zhat$, with amplitudes
$h_+$ and $h_\times$ referred to $\hat x$ and $\hat y$,
Eqs.~\eqref{eq:deflection} and~\eqref{eq:mu_def} give,
in the basis $(\ethat,\ephat)$ of section~\ref{sec:ebmodes},
\begin{equation}
\mu_\theta \pm i\,\mu_\phi = -\tfrac12\,\sin\theta\;e^{\mp2i\phi}
   \left(\dot h_+ \pm i\,\dot h_\times\right) .
\label{eq:single_wave_spin1}
\end{equation}
This means that the spin-$(+1)$ field contains only $m = -2$ and the spin-$(-1)$ field
only $m = +2$. By Eq.~\eqref{eq:spin1}, $a^E_{\ell,2} + i\,a^B_{\ell,2} = 0$ and
$a^E_{\ell,-2} - i\,a^B_{\ell,-2} = 0$, so that
\begin{equation}
a^E_{\ell,\pm2} = \mp\,i\,a^B_{\ell,\pm2} ,
\qquad
a^E_{\ell m} = a^B_{\ell m} = 0 \quad (m\neq\pm2) ,
\label{eq:aE_aB_wave}
\end{equation}
for every $\ell$ and polarisation, and $|\aE| = |\aB|$. A rotation to a generic
direction $\phat$ mixes the coefficients at fixed $\ell$ unitarily, which preserves
$\sum_m|a^{X}_{\ell m}|^2$ for $X = E$ and $B$ separately. Therefore
$\widehat C^{E}_\ell = \widehat C^{B}_\ell$ for every single wave, which is a stronger
statement than the equality of the ensemble averages for a superposition of waves with
independent phases. \newtext{It does not extend to a coherent sum. Since
Eq.~\eqref{eq:deflection} gives $\delta\bm{n}_{-\phat}(-\nhat) = -\delta\bm{n}_{\phat}(\nhat)$
for the same $h_{ij}$, two such waves in phase at the observer produce a field that is
odd under $\nhat\to-\nhat$, with only $E$ at even and $B$ at odd multipoles, and the
cross terms responsible for this vanish on average only for independent phases.} The equality does not arise from a split of the polarisations
between the two parities, since a purely plus-polarised wave already carries equal $E$
and $B$ power, and we have verified Eq.~\eqref{eq:aE_aB_wave} numerically for several
polarisations and directions.

Since the field is real, $a^X_{\ell,-m} = (-1)^m a^{X*}_{\ell m}$, and
Eq.~\eqref{eq:aE_aB_wave} also gives
$\sum_m \aE\, a^{B*}_{\ell m} = -i|a^B_{\ell,2}|^2 + i|a^B_{\ell,-2}|^2 = 0$, which
rotations preserve. Hence $\langle\Cl{EB}\rangle = 0$ for an instantaneous map of any
background, even a fully circularly polarised one, and numerically we find
$|\widehat C^{EB}_\ell/\widehat C^{E}_\ell| < 3\times10^{-4}$ at $N_{\rm side} = 64$. In
fact, at fixed time a circularly polarised wave is a linearly polarised wave with a
rotating polarisation angle. Its handedness appears only in the frequency domain, where
the $EB$ cross spectrum is imaginary and proportional to the circular
polarisation~\cite{Caliskan:2023cqm,Inomata:2024kfm}, so that it can only be measured
with epoch astrometry. This means that the $EB$ spectrum of a proper-motion map is a null
test for chiral backgrounds as well. In contrast with~\cite{Liang:2023pbj}, which reports
an equal-time $EB$ correlation for chiral backgrounds, we therefore find $C^{EB}_\ell = 0$
at equal times, in agreement with~\cite{Caliskan:2023cqm,Inomata:2024kfm}.

The same reality condition applies on every sky, since it makes the terms $m$ and $-m$
of $\sum_m \aE\, a^{B*}_{\ell m}$ complex conjugates, so that the sum is real and cannot
be proportional to $iV$. The constraint on $V$ obtained in~\cite{Jaraba:2025parity} from
the equal-time quadrupole of the \textit{Gaia} and VLBA proper motions uses the
formalism of~\cite{Liang:2023pbj}, in which every Fourier mode has positive frequency, so
that the field is complex. Its estimator is the imaginary part of the terms with $m>0$
alone, which is opposite to that of the terms with $m<0$. This means that it depends on
the orientation of the coordinate axes and has zero mean for any isotropic background,
chiral or not.

\section{From the strain spectrum to the measured quadrupole}
\label{app:normalisation}

In this appendix, we derive Eq.~\eqref{eq:omega_eff} from the definition~\eqref{eq:hc_main}
of the characteristic strain, following the signal through the deflection, its time
derivative and the fit that produces the catalogue proper motions. We write the
background as a superposition of plane waves~\cite{Allen:1997ad,Maggiore:1999vm},
\begin{multline}
h_{ij}(t,\bm{x}) = \sum_{A=+,\times}\int_{-\infty}^{\infty} df \int d^2\phat\;
 \tilde h_A(f,\phat)\, e^A_{ij}(\phat)
\\
\times\, e^{2\pi i f (t - \phat\cdot\bm{x}/c)} ,
\label{eq:plane_waves}
\end{multline}
with $\tilde h_A(-f,\phat) = \tilde h_A^*(f,\phat)$ for a real field and polarisation
tensors normalised as $e^A_{ij}e^{A'ij} = 2\delta_{AA'}$. For a stationary, isotropic,
unpolarised and Gaussian background, the amplitudes are uncorrelated between
frequencies, directions and polarisations,
\begin{equation}
\left\langle \tilde h_A(f,\phat)\,\tilde h^*_{A'}(f',\phat')\right\rangle
 = \delta_{AA'}\,\delta(f-f')\,\delta^2(\phat,\phat')\,\frac{h_c^2(|f|)}{16\pi\,|f|} ,
\label{eq:hh_stats}
\end{equation}
which gives $\langle h_{ij}h^{ij}\rangle = 2\int_0^\infty df\,h_c^2/f$, i.e.\
Eq.~\eqref{eq:hc_main}. The factor $\delta(f-f')$ makes every quadratic quantity below a
sum over frequencies without cross terms. With the energy density of the background,
$\rho_{\rm gw} = c^2\langle \dot h_{ij}\dot h^{ij}\rangle/32\pi G$, where $G$ is Newton's
constant, and the critical density, $\rho_c = 3c^2H_0^2/8\pi G$, the energy density per
logarithmic frequency interval in units of the critical density is
\begin{equation}
\Omega_{\rm GW}(f) \equiv \frac{1}{\rho_c}\,\frac{d\rho_{\rm gw}}{d\ln f}
 = \frac{2\pi^2 f^2 h_c^2(f)}{3H_0^2} ,
\label{eq:omega_hc}
\end{equation}
since a time derivative multiplies each component of Eq.~\eqref{eq:plane_waves} by
$2\pi i f$.

Equation~\eqref{eq:deflection} is linear in $h_{ij}$ and, in the distant-source limit,
does not depend on $f$, so that each component of Eq.~\eqref{eq:plane_waves} deflects
$\nhat$ by its amplitude times a pattern that is fixed by $\phat$ and $A$. Averaging over
$\nhat$, $\phat$ and the polarisations, we find
\begin{equation}
\frac{1}{4\pi}\int d\Omega_{\nhat}\,\big\langle|\dnv(\nhat)|^2\big\rangle
 = \frac{1}{12}\,\big\langle h_{ij}h^{ij}\big\rangle ,
\label{eq:Rcoeff}
\end{equation}
which we have verified numerically at $N_{\rm side} = 32$, $64$ and $128$. Since the
pattern does not depend on $f$, every frequency has the angular
spectrum~\eqref{eq:cl_response}. The time derivative multiplies each component by
$2\pi i f$, so that
\begin{equation}
\frac{d\left\langle|\bm{\mu}|^2\right\rangle}{d\ln f} = (2\pi f)^2\,\frac{h_c^2}{6}
 = H_0^2\,\Omega_{\rm GW}(f) ,
\label{eq:mu2_hc}
\end{equation}
in which all numerical factors cancel. For a background confined to a narrow band, this
gives $\langle|\bm{\mu}|^2\rangle = H_0^2\,\Omega_{\rm GW}$, with
$H_0 = 2.268\times10^{-18}\ \mathrm{s^{-1}} = 14.76\ \muasyr$ for $h_{70} = 1$.

\label{app:norm_fit}\label{sec:transfer}
The catalogue, however, contains the slope of the five-parameter fit over the baseline
$T$ rather than the instantaneous proper motion. The fit is linear in the time series
and acts on each component separately. For $\eta(t) = a_0\sin(2\pi f t + \varphi)$, with
$t$ measured from the mean epoch $\bar t$ of section~\ref{sec:dr4_sim} and $|t| \leq T/2$, only the odd part,
$a_0\cos\varphi\,\sin(2\pi ft)$, contributes (appendix~\ref{app:fivepar}), and in the
continuum limit
\begin{align}
\hat\mu &= \mathcal{R}(fT)\ \dot\eta(\bar t) ,
\qquad u \equiv \pi f T ,
\nonumber\\
\mathcal{R}(fT) &= \frac{3\left(\sin u - u\cos u\right)}{u^{3}} = \frac{3\,j_1(u)}{u} ,
\label{eq:transfer}
\end{align}
with $\dot\eta(\bar t) = 2\pi f a_0\cos\varphi$. The phase cancels, so that the catalogue
proper motion is the true one at the mean epoch times $\mathcal{R}(fT)$, realisation by
realisation. Since $\sin u - u\cos u = u^3/3 + O(u^5)$, the response tends to unity as
$fT\rightarrow0$. It stays within $6\%$ of unity for $fT \lesssim 1/4$, is $0.77$ at
$fT = 1/2$ and $0.30$ at $fT = 1$, and above $fT\simeq1$ it alternates in sign and decays
as $3/(\pi fT)^2$, so that the catalogue proper motion is a low-pass filtered deflection
rate. These results hold well below the Nyquist frequency of the sampling,
$n_{\rm ep}/2T \sim 7\,\mathrm{yr}^{-1}$ for $37$ transits. Since components at
different frequencies remain uncorrelated, the mean-square catalogue proper motion is
$\langle|\bm{\mu}|^2\rangle = H_0^2\int d\ln f\,\Omega_{\rm GW}(f)\,\mathcal{R}^2(fT)$, and
since $\mathcal{R}^2$ averages to $9/2(\pi fT)^4$ above $1/T$, the integral converges for
spectra less steep than $f^{4}$.

Finally, since the fit acts on time and not on direction, the catalogue proper motions
have the angular spectrum~\eqref{eq:cl_response}, with $5/6$ of the power at $\ell = 2$.
Hence $\langle|\bm{\mu}|^2\rangle = \tfrac{6}{5}\langle|\bm{\mu}|^2\rangle_{\ell=2}$,
which gives Eq.~\eqref{eq:omega_eff} and, in terms of the measured spectra,
\begin{equation}
\Omega_{\rm eff} = \frac{6}{5}\,\frac{\left\langle|\bm{\mu}|^2\right\rangle_{\ell=2}}{H_0^2}
 = \frac{3}{2\pi}\,\frac{C_2^{E}+C_2^{B}}{H_0^2} .
\label{eq:omega_from_P2}
\end{equation}
The factor $6/5$ extrapolates from the quadrupole to the total power and is absent when
the observed multipoles are summed. Since
$\sum_{\ell\geq2}(2\ell+1)(\Cl{E}+\Cl{B}) = 6(C_2^E+C_2^B)$ for the response
spectrum, the two constructions agree identically, and to $0.1\%$ when the sum is
truncated at $\ell = 9$. This means that a disagreement between them on real data shows
that the spectrum does not have the shape of a background (section~\ref{sec:comparison}).

\section{The astrometric fit}
\label{app:fivepar}\label{sec:parity_in_time}

In this appendix, we describe the five-parameter fit that produces the catalogue proper
motions, and we show that it removes the part of any time series that is even about the
mean epoch. For each source, \textit{Gaia} publishes the parameters of the five-parameter
model of AGIS~\cite{Lindegren:2012agis,Lindegren:2020xqm}, fitted to $\sim10^2$
along-scan measurements. Linearised, the along-scan displacement at epoch $t_e$ is
\begin{align}
\mathrm{AL}(t_e) =\;& \Delta\alpha^{*}\sin\psi_e + \Delta\delta\cos\psi_e
  + \varpi\,\Pi(t_e) \nonumber\\
 &+ \mu_{\alpha*}\,(t_e-\bar t)\sin\psi_e
  + \mu_{\delta}\,(t_e-\bar t)\cos\psi_e ,
\label{eq:fivepar}
\end{align}
where $\psi_e$ is the scan position angle, measured from north to east, $\Pi(t_e)$ is the
parallax factor, which has a period of one year, and $\bar t$ is the mean epoch
of section~\ref{sec:dr4_sim}. The catalogue refers the positions to the reference epoch
J2016.0 rather than to $\bar t$, but since the position offsets are fitted, this choice
changes only the offsets and leaves the fitted proper motion unchanged. The fitted parameters are the position offsets
$\Delta\alpha^{*} \equiv \Delta\alpha\cos\delta$ and $\Delta\delta$, the parallax
$\varpi$, and the two components of the proper motion, which are the catalogue columns
\code{pmra} and \code{pmdec}. Each transit measures the displacement only along the scan,
so that the two components on the sky are separated by the spread of the scan angles,
which makes the uncertainties anisotropic. The epochs and the scan angles depend only on
the scanning law and on the position of the source.

The model is linear in the parameters, with known functions of time, so that the fit is
a linear least-squares problem. For each component, the whole time dependence that it
can describe is the span of $\{1,\ \Pi(t),\ t-\bar t\}$, onto which any motion of the
source is projected, while the orthogonal part survives only in the residuals. Neither
feature is altered by the simultaneous solution for the attitude, the calibration and the
global parameters, nor by the two- and six-parameter solutions~\cite{Lindegren:2020xqm}.
Removing the position and parallax terms,
\begin{equation}
\eta(t_e) \equiv \mathrm{AL}(t_e)
   - \Delta\alpha^{*}\sin\psi_e - \Delta\delta\cos\psi_e
   - \varpi\,\Pi(t_e) ,
\label{eq:presidual}
\end{equation}
leaves $\eta(t_e) = [\mu_{\alpha*}\sin\psi_e + \mu_\delta\cos\psi_e](t_e-\bar t)$, plus
anything that the model does not describe, and we treat $\eta(t)$ as a single component
with proper motion $\mu$. Minimising $\sum_e [\,\eta(t_e) - \mu (t_e-\bar t)\,]^2$ gives
the catalogue proper motion and its uncertainty,
\begin{equation}
\hat\mu = \frac{1}{S_{tt}}\sum_e (t_e - \bar t)\; \eta(t_e) ,
\qquad
\sigma_\mu^2 = \frac{\sigma_{\rm ep}^2}{S_{tt}} ,
\label{eq:slope}
\end{equation}
where $S_{tt} \equiv \sum_e (t_e-\bar t)^2$ and $\sigma_{\rm ep}^2$ is the variance of
independent per-epoch errors. The slope is therefore the projection of $\eta$ onto
$t-\bar t$, and its uncertainty gives Eq.~\eqref{eq:sigma_ep}.

The slope maps to zero the part of any time series that is even about the mean epoch,
whatever its amplitude. Decomposing
\begin{equation}
\eta = \eta_{+} + \eta_{-} ,
\qquad
\eta_{\pm}(t) \equiv \tfrac{1}{2}\left[\,\eta(t) \pm \eta(2\bar t - t)\,\right] ,
\label{eq:time_parity}
\end{equation}
with $\eta_{\pm}(2\bar t - t) = \pm \eta_{\pm}(t)$, the slope~\eqref{eq:slope} is the
inner product with the odd function $t-\bar t$, so that
\begin{equation}
\hat\mu\,[\,\eta_{+}] = 0 ,
\qquad
\hat\mu\,[\,\eta\,] = \hat\mu\,[\,\eta_{-}] .
\label{eq:only_odd}
\end{equation}
For epochs symmetric about $\bar t$, the even parts of each pair of epochs cancel, while
their odd parts add. For a real scanning law, the cancellation holds to the extent that
the epochs cover the baseline evenly, and exactly in the continuum limit, while a
constant offset is always removed, since $\sum_e(t_e-\bar t) = 0$. The criterion is the
parity in time, and not the return of the source to its starting point. In fact, over one
full cycle of amplitude $a_0$ a sine about the mid-point gives $\hat\mu = 6a_0/\pi T$,
which is $3/\pi = 0.95$ of the slope of a linear drift with the same excursion
$\pm a_0$, while a cosine gives exactly zero.

This removal is the origin of the response~\eqref{eq:transfer}, rather than an additional
factor of two. At low frequency, the even part of a sinusoid with random phase is
essentially a constant offset, which is degenerate with the position, so that the
response tends to unity as $fT\rightarrow0$ and becomes a genuine loss only for
$fT \gtrsim 1$. The even part is lost from the catalogue but not from the mission, since
it inflates the residuals of the fit, which are flagged by the excess noise and by the
renormalised unit-weight error. These quantities are positive-definite and carry no
direction, but the even part will be accessible with the DR4 epoch astrometry
(section~\ref{sec:dr4}).

\section{The coupling matrices}
\label{app:coupling}

In this appendix, we give the coupling matrices of Eq.~\eqref{eq:master}. The mask is
$w(\nhat) = 1$ on the footprint of section~\ref{sec:masking} and $w(\nhat) = 0$
elsewhere, and its angular power spectrum and correlation function are
\begin{align}
W_L &= \frac{1}{2L+1}\sum_{M=-L}^{L}\left|w_{LM}\right|^2 ,
\nonumber\\
\xi_w(\beta) &= \sum_{L}\frac{2L+1}{4\pi}\,W_L\,P_L(\cos\beta) ,
\label{eq:mask_spectrum}
\end{align}
where $w_{LM}$ are the harmonic coefficients of $w$, $P_L$ are the Legendre polynomials
and $\beta$ is the angular separation, so that $\xi_w = 1$ on the full sky. Since the
masked field is a product in pixel space, its correlation functions are those of the
field times $\xi_w$, and the pseudo-spectra~\eqref{eq:cl_estimator} satisfy
Eq.~\eqref{eq:master} with
\begin{align}
M^{\pm}_{\ell\ell'} ={}& \frac{2\ell'+1}{4}\int_{-1}^{1} d\cos\beta\ \xi_w(\beta)
\nonumber\\
 &\times\Big[d^{\ell}_{1,1}(\beta)\,d^{\ell'}_{1,1}(\beta)
   \pm d^{\ell}_{1,-1}(\beta)\,d^{\ell'}_{1,-1}(\beta)\Big] ,
\label{eq:coupling_int}
\end{align}
where the spin-1 reduced Wigner functions are given by the Jacobi polynomials as
\begin{align}
d^{\ell}_{1,1}(\beta) &= \cos^2\!\tfrac{\beta}{2}\;P^{(0,2)}_{\ell-1}(\cos\beta) ,
\nonumber\\
d^{\ell}_{1,-1}(\beta) &= \sin^2\!\tfrac{\beta}{2}\;P^{(2,0)}_{\ell-1}(\cos\beta) .
\label{eq:wigner_jacobi}
\end{align}
Expanding $\xi_w$ in Legendre polynomials and integrating the product of three reduced
Wigner functions gives the equivalent form in terms of $3j$ symbols~\cite{Chon:2003gx},
\begin{align}
M^{\pm}_{\ell\ell'} ={}& \frac{2\ell'+1}{8\pi}\sum_{L}(2L+1)\,W_L
 \begin{pmatrix}\ell & \ell' & L\\ 1 & -1 & 0\end{pmatrix}^{2}
\nonumber\\
 &\times\left[1\pm(-1)^{\ell+\ell'+L}\right] ,
\label{eq:coupling_3j}
\end{align}
which is the spin-2 expression used for the polarisation of the CMB with the spins
lowered to one. This shows that $M^{+}$ couples the multipoles with $\ell+\ell'+L$ even
and $M^{-}$ those with $\ell+\ell'+L$ odd. On the full sky $W_L = 4\pi\,\delta_{L0}$, so
that $M^{+}_{\ell\ell'} = \delta_{\ell\ell'}$ and $M^{-}_{\ell\ell'} = 0$, and we find
that the two forms agree to $10^{-13}$ on our mask. Since the pseudo-spectra are not normalised
by the sky fraction, on a cut sky $\sum_{\ell'}(M^{+}_{\ell\ell'}+M^{-}_{\ell\ell'}) =
f_{\rm sky}$, and for our footprint $M^{+}_{22}\simeq 0.55$.

\section{Robustness of the quadrupole}
\label{app:robustness}

In this appendix, we collect the tests of the dependence of the measured quadrupole on
the choices made in section~\ref{sec:pipeline}.

\begin{figure}[t]
\includegraphics[width=\columnwidth]{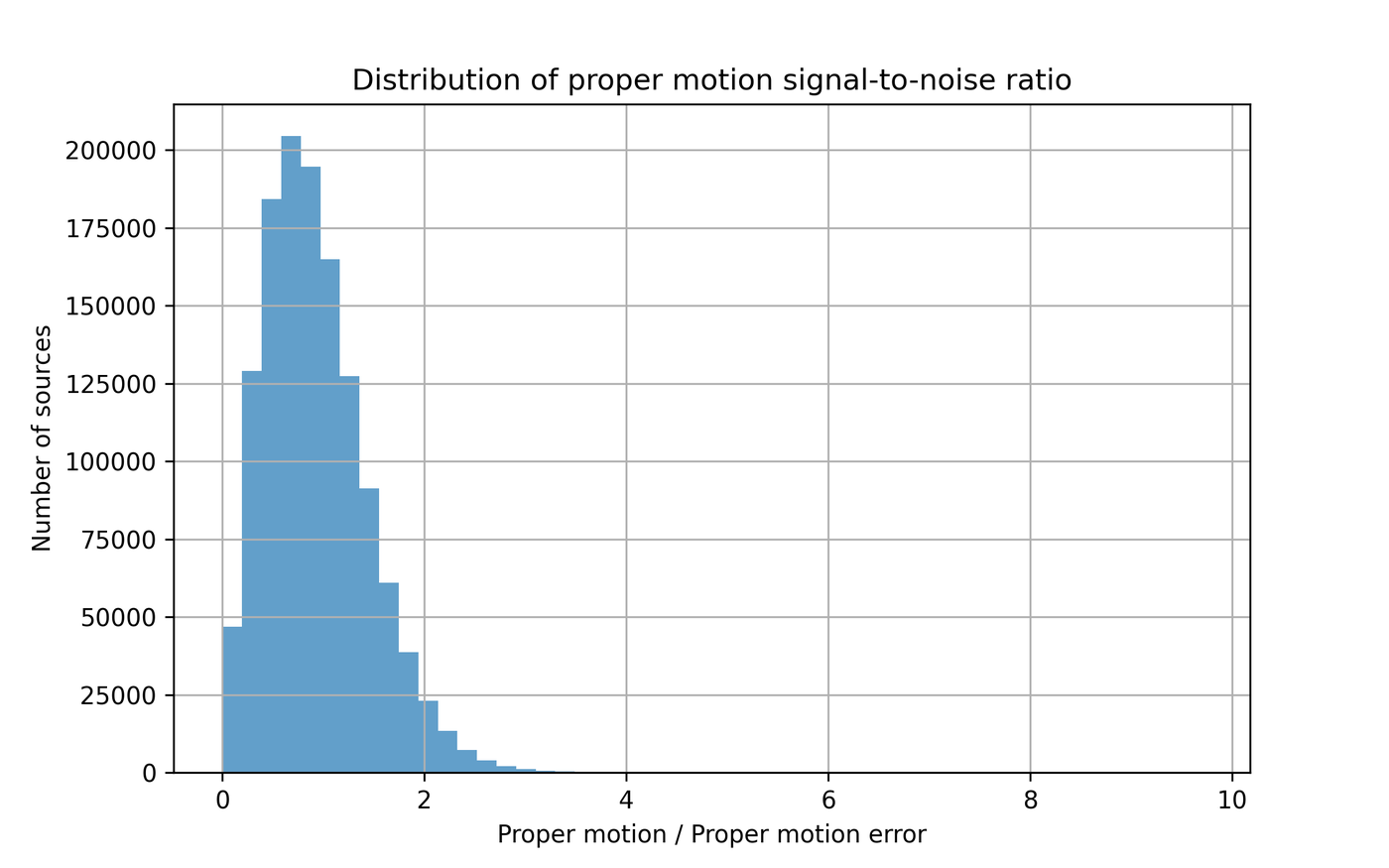}
\caption{Distribution of the total proper-motion S/N in Quaia. The cut at
$\mathrm{S/N}=2$ keeps $96.6\%$ of the sample but removes $15\%$ of the
proper-motion variance.}
\label{fig:snr}
\end{figure}

Figure~\ref{fig:snr} shows the distribution of the total proper-motion S/N in Quaia. To
test whether the cut at $\mathrm{S/N} = 2$ imprints structure on the maps, we rebuild
them for several thresholds on the footprint of the full sample, which keeps the mask
fixed (Table~\ref{tab:snrcut}). The estimate of $\Omega_{\rm GW}$ changes by $3\%$
between the default cut and no cut, and by about $1\%$ among the looser thresholds,
while without any cut the low-multipole excess remains a factor of $14$ above the noise.
This shows that the excess is a property of the data rather than of the selection. The
entry without a cut refers only to our selection, since Quaia already excludes the
sources with $\mu > 10^{0.4(G-18.25)}\ \masyr$~\cite{StoreyFisher:2023cwr}. These are
$39\,470$ sources, or $2.6\%$ of its parent sample, at $2.2$ to $7$ times
$(\sigma_{\alpha*}^2+\sigma_\delta^2)^{1/2}$ for $G = 16$ to $20$.

\begin{table}[t]
\centering
\caption{Effect of the proper-motion S/N selection on the quadrupole, on the
footprint of the full sample. Spectra in $\muas^2\,\mathrm{yr}^{-2}$.}
\label{tab:snrcut}
\begin{ruledtabular}
\begin{tabular}{lrccc}
S/N cut & Sources & $C_2^{E}$ & $C_2^{B}$ & $\Omega_{\rm GW}$ \\
\hline
none  & $1\,295\,502$ & $21.54$ & $7.93$ & $0.0645$ \\
$<10$ & $1\,295\,500$ & $21.55$ & $7.93$ & $0.0646$ \\
$<5$  & $1\,295\,329$ & $21.80$ & $7.47$ & $0.0641$ \\
$<3$  & $1\,293\,052$ & $22.38$ & $6.70$ & $0.0637$ \\
$<2$  & $1\,251\,453$ & $23.31$ & $6.99$ & $0.0663$ \\
\end{tabular}
\end{ruledtabular}
\end{table}

Including the correlation $\rho_i$ in the pixel mean~\eqref{eq:pixel_mean}, instead of
averaging each component separately, lowers the noise quadrupole by $1.5\%$, from
$N_2^{E} = N_2^{B} = 1.084$ to $1.068$ and $1.062\ \muas^2\,\mathrm{yr}^{-2}$, and
splits the noise between $E$ and $B$ by less than $1\%$. In turn, it raises the measured
quadrupole from $C_2^{E} = 21.8$ and $C_2^{B} = 6.8$ to $24.2$ and
$7.0\ \muas^2\,\mathrm{yr}^{-2}$, and the bound by $9\%$, since it reweights the sources
that carry the correlated component of section~\ref{sec:corrnoise}. The parity
statistics of section~\ref{sec:parity_result} change by only $0.1\sigma$, and at
$40\le\ell\le60$ the ratio of the spectra to the noise is unchanged.

The bound is also stable against the definition of the footprint. Varying the Galactic
cut over $10^\circ$--$20^\circ$ and the occupancy threshold over $5$--$10$ sources per
pixel changes the face value of $\Omega_{\rm GW}$ within $5.7$--$6.8\times10^{-2}$, while
$f_{\rm sky}$ changes by a factor of $1.2$ and the sample by $12\%$. Admitting pixels
with fewer than five sources lowers it by up to $25\%$, since their large uncertainties
enter the uniformly weighted transform through their cross term with the measured
pattern. Changing the pixel size over $N_{\rm side} = 16$--$128$ and the occupancy
threshold over $1$--$20$ moves the bound within $0.14$--$0.20$, and the limit from twice
the $B$-mode power within $0.021$--$0.063$. This variation comes mostly from $C_2^{B}$,
which ranges over $2.7$--$9.9\ \muas^2\,\mathrm{yr}^{-2}$, while $C_2^{E}$ stays within
$20$--$26$ and $D$ within $910$--$1190\ \muas^2\,\mathrm{yr}^{-2}$, with no trend with the
pixel size.

To test whether this spread is expected, we simulate skies with the measured spectra and
the per-source noise, and pixelise them in fourteen of these ways. For a single
sky, the difference between the largest and the smallest value of $C_2^{B}$ has a median
of $5.0$ and a $95$th percentile of $11.0$$\ \muas^2\,\mathrm{yr}^{-2}$,
against $7.2$ in the data.
The spread is therefore the scatter of the estimator under a change of the weights of the
sources, and our default choice of $N_{\rm side} = 64$ with five sources per pixel lies
within it.

\section{Amendment to \texorpdfstring{Ref.~\cite{Mentasti:2025unified}}{Mentasti and Contaldi (2025)}: the sign of the
convergence response}
\label{app:amendment}

The analysis in~\cite{Mentasti:2025unified} contains a sign error in the convergence
response and a compensating error in the rotation response, in both the arXiv and the
published versions. We list the corrections below, quoting the published equation
numbers with the arXiv ones in square brackets.
\begin{itemize}
\item Eq.~(3.2) [(15)]: $F^E_\kappa = -F^E_z$, and $F^E_\omega = -i\,F^E_\kappa$
      instead of $+i\,F^E_\kappa$.
\item Eq.~(3.6) [(19)]: $q^{\kappa,E}_\ell = -\,q^{z,E}_\ell$.
\item Eqs.~(3.8) and (3.10) [(21) and (23)]: $A^{\kappa,E}_\ell = -A^{z,E}_\ell$ and
      $A^{\omega,E}_\ell = -i\,A^{\kappa,E}_\ell$. The final
      $A^{\omega,E}_\ell = i(-1)^\ell\,4\pi\,{}_2\mathcal{N}_\ell$ is correct as
      printed, since the two errors cancel.
\item Table~3 [Table~III], Einsteinian column: $C^{z\kappa}_\ell$, $C^{\kappa\delta}_\ell$
      and $C^{\kappa\gamma}_\ell$ change sign.
\item Table~1 [Table~I]: the correlation functions with a single $\kappa$ change sign,
      namely $\Gamma^{z\kappa}$ and $\Gamma^{\kappa z}$ in the first row, the four
      $\kappa\delta$ entries in the second and the four $\kappa\gamma$ entries in the
      third.
\end{itemize}
The auto-spectra, the entries without $\kappa$ and the non-Einsteinian results are
unaffected. The correct relation, $\kappa = -z$ wave by wave for the Earth terms, gives
$\Gamma^{z\kappa}(\beta) = -\Gamma^{zz}(\beta)$ and fixes the sign of the correlation
between timing residuals and astrometric $E$ modes.

\bibliographystyle{apsrev4-2}%

\bibliography{refs}

\end{document}